%% file: main.tex
\documentclass[lettersize,journal]{IEEEtran}

\usepackage[utf8]{inputenc}
\usepackage[table]{xcolor}

\usepackage{wrapfig}
\usepackage{tikz}
\usetikzlibrary{matrix,calc}

\usepackage[normalem]{ulem}
\usepackage{array}
\usepackage[caption=false,font=normalsize,labelfont=sf,textfont=sf]{subfig}
\usepackage{textcomp}
\usepackage{stfloats}
\usepackage{url}
\usepackage{xurl}
\usepackage{verbatim}
\usepackage{graphicx}
\usepackage{cite}

\graphicspath{{images/}}

\usepackage{amsmath,amssymb,amsfonts}
\usepackage{mathtools}
\usepackage{amsthm}
\usepackage{comment}

\usepackage{algorithmic}
\usepackage[ruled,boxed,linesnumbered,vlined]{algorithm2e}

\usepackage{soul}
\usepackage{colortbl}
\usepackage{circuitikz}
\usepackage{adjustbox}
\usepackage{bm}
\usepackage{setspace}
\usepackage{multirow}
\usepackage{lscape}
\usepackage{rotating}
\usepackage{siunitx}
\usepackage{paralist}
\usepackage{todonotes}
\usepackage{booktabs}
\usepackage{floatflt}
\usepackage{makecell}

\usepackage[hidelinks]{hyperref}

\newtheorem{theorem}{Theorem}

\newcolumntype{C}[1]{>{\centering\arraybackslash}m{#1}}
\newcolumntype{L}[1]{>{\arraybackslash}m{#1}}
\newcolumntype{R}[1]{>{\raggedleft\arraybackslash}p{#1}}

\definecolor{lightred}{RGB}{247,220,220}
\definecolor{midred}{RGB}{240,180,180}
\definecolor{lightgreen}{RGB}{220,242,226}
\definecolor{midgreen}{RGB}{180,225,190}
\definecolor{lightblue}{RGB}{225,235,250}
\definecolor{headergray}{RGB}{235,235,235}

\AtBeginDocument{%
    }

\title{PolyCoD: A \underline{Poly}nomial-Time Holistic Approach
for \underline{Co}nflict \underline{D}etection in Open RAN}

\author{Samik~Acharya$^{*}$,
        Sumana~Ghosh$^{*}$,
        Snigdha~Das$^{\dagger}$,
        and~Rana~Pratap~Sircar$^{\dagger}$%
\thanks{$^{*}$Samik Acharya and Sumana Ghosh are with the
Computer and Communication Sciences Division,
Indian Statistical Institute, Kolkata 700108, India
(e-mail: samikacharya25\_t@isical.ac.in;
sumana@isical.ac.in).}%
\thanks{$^{\dagger}$Snigdha Das and Rana Pratap Sircar
are with Ericsson Research, India
(e-mail: snigdha.das@ericsson.com;
rana.pratap.sircar@ericsson.com).}%
}

\begin{document}

\maketitle


\input{1_abstract}




\input{2_intro}


\input{3_back}


\input{4_proposedmethod}


\input{5_experiment_and_results}


\input{6_relatedworks}


\input{7_concl}


\bibliographystyle{IEEEtran}
\bibliography{8_reference}

\end{document}

%% file: 1_abstract.tex
\begin{abstract}
Open Radio Access Network (O-RAN) is an open, flexible architecture with standardized non-aggregated interoperable interfaces. In O-RAN, extended applications (xApps) are deployed within the RAN intelligent controller for various network optimizations. However, these xApps can create conflicts due to different and opposing optimization objectives, affecting network performance and stability. Traditional learning-based models and statistical methods used for conflict detection incur high computational overhead, making them practically challenging to dynamically use within the strict real-time budget of O-RAN. 
In contrast, this work presents PolyCoD, an efficient, scalable, two-phase conflict detection technique that models relationships among xApps, their associated parameters, and KPIs using hypergraph and graph structures, and performs matrix operations to detect and classify direct, indirect, and implicit conflicts at runtime. To the best of our knowledge, it is the first work to achieve polynomial-time complexity for detecting all three types of conflict; thus, it is highly practical for real-time O-RAN deployment. 
PolyCoD is implemented in both Python and MATLAB, with a 5G Toolbox-based real-time setup for exhaustive evaluation and validation. The scalability is tested with large-scale network sizes. Experimental results demonstrate that PolyCoD provides better conflict detection capability while significantly reducing runtime compared to existing methods. Thus, it establishes its efficacy and applicability in real-time, dynamic, large-scale O-RAN environments, supporting a dependable design.
\end{abstract}



%% file: 2_intro.tex
\section{Introduction  \label{sec:intro}}
\noindent  
The evolution of wireless communication networks toward 6G is driving the need for massive device connectivity, ultra-low latency, dependability, and highly reliable network operation. These needs arise from a wide range of real-time and mission-critical applications, including autonomous transportation, industrial automation, healthcare, and vehicle-to-everything (V2X) communication. To support such applications, 6G networks must meet diverse system requirements, including seamless mobility, strict real-time guarantees, and robust service continuity. However, as networks become more intelligent and automated, overall network behavior becomes more complex and more sensitive to control inconsistencies. 

The Open Radio Access Network (O-RAN) paradigm has emerged as a promising option, offering a non-aggregated, interoperable architecture that enables the deployment of multi-vendor software-based network control functions \cite{polese2023understanding,ericsson_rapp_2021}. 
Intelligence in O-RAN architecture, to provide AI-native critical functionalities for 6G, is developed through the RAN Intelligent Controller (RIC), having three layers, namely, Real-Time RIC, Near-Real-Time RIC (Near-RT RIC), and Non-Real-Time RIC, operating at the time scale of $\leq$\SI{10}{\milli\second}, \SI{10}{\milli\second}-\SI{1}{\second}, and $\geq$\SI{1}{\second}, respectively. 
This work focuses on Near-RT RIC. 


The Near-RT RIC hosts various {\em eXtended Applications (xApps)}, which are third-party control applications designed to optimize specific network objectives, such as mobility management, traffic steering, load balancing, etc. Since xApps are developed independently by different vendors and target different optimization objectives, their actions can interfere with one another.
For instance, an xApp that aims to maximize throughput by allocating more resources may interfere with another that seeks to minimize energy consumption simultaneously by limiting resource usage, leading to opposing control decisions~\cite{del2025pacifista}. 
Such inconsistent control decisions create {\em conflicts} that, if not detected promptly, can destabilize control behavior and degrade overall network performance, preventing the network from meeting stringent 6G requirements.

{\bf Existing Works:} A handful of recent studies address the conflict detection problem in O-RAN using AI-based or learning-enabled approaches~\cite{wadud2026ai,del2025pacifista,shami2025ran,varshney2025xai4c,zolghadr2025learning}. 
Although these methods provide substantially greater detection capability than traditional rule-based methods, they generally require huge training overhead, which may limit their practical applicability in Near-RT RIC, given the strict timing constraint of \SI{10}{\milli\second}-\SI{1}{\second}. In contrast, statistical learning-based approaches, such as KS-Distance~\cite{del2025pacifista}, avoid expensive model training but may incur high execution time for complex, large network structures because they rely on repeated comparisons of cumulative distributions to identify conflicts. 
Moreover, existing approaches~\cite{wadud2026ai,shami2025ran, del2025pacifista, zolghadr2025learning, varshney2025xai4c} rarely report scalability for large-scale O-RAN networks with hundreds of xApps and thousands of parameters, a key requirement for practical O-RAN deployments.

{\bf Overview and Novelty:} To address these limitations, we propose {\em PolyCoD - an efficient, polynomial-time holistic conflict detection framework} for O-RAN that detects three major conflict types available therein. 
In particular, PolyCoD operates in two phases: the {\em static phase} detects direct and indirect conflicts, whereas the {\em dynamic phase} identifies implicit conflicts that arise at runtime. 
Conflict detection and classification are achieved by performing matrix operations on the incidence and adjacency matrices of the underlying hypergraph and graph structures that capture xApp-parameter-KPI relationships. 
The novelty of PolyCoD lies in its ability to model relationships among xApps, control parameters, and KPIs in a structured and scalable manner, while offering improved conflict detection and classification within the Near-RT RIC time budget. Moreover, the time complexity of PolyCoD has been theoretically proven to be polynomial-time, making it suitable for real-time, dynamic, large-scale O-RAN environments with greater runtime adaptability.  

\begin{figure}[h]
    \centering
\includegraphics[width=\columnwidth,height=5.5cm,keepaspectratio]{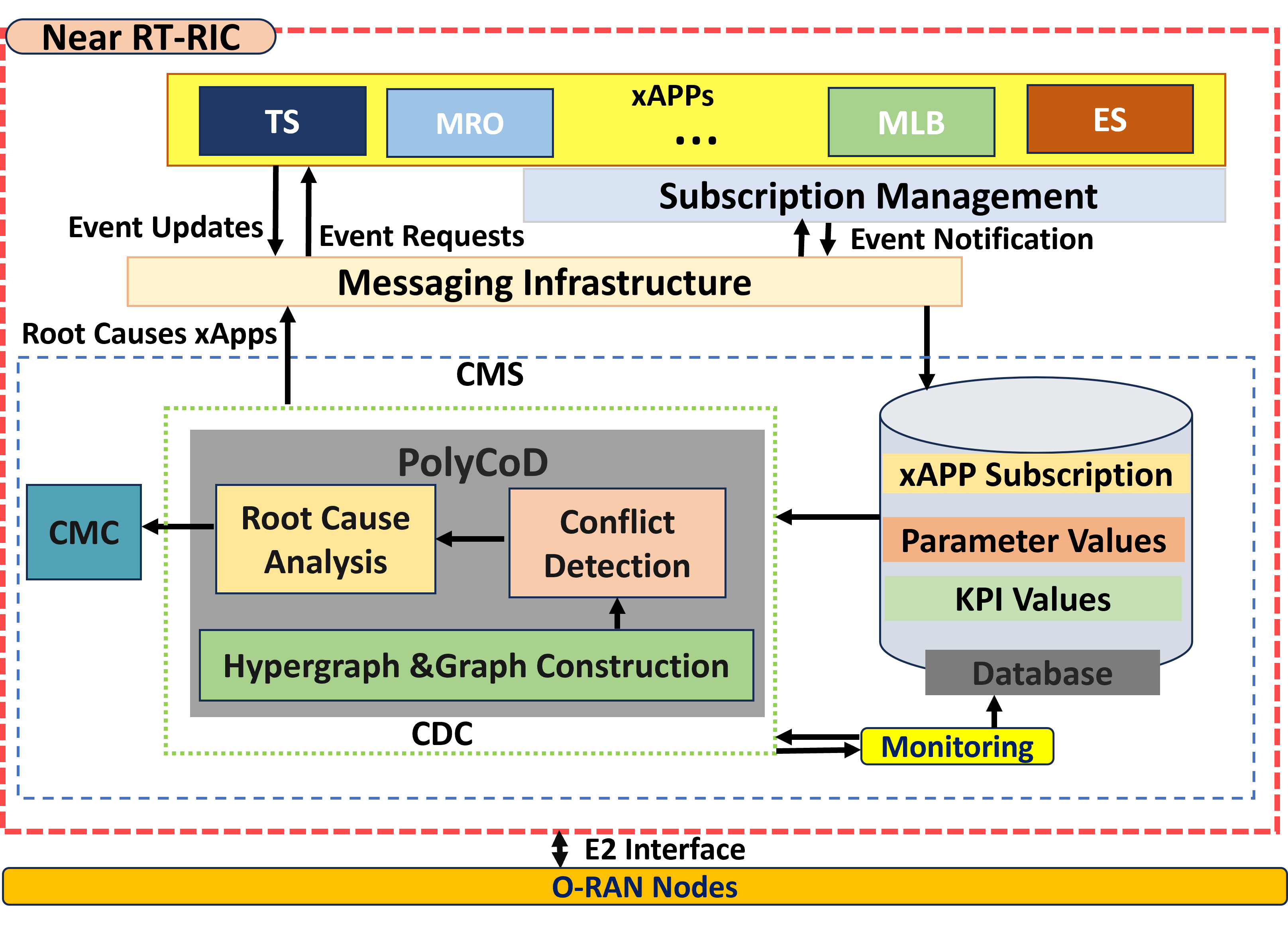}
    \caption{{\small Integrating PolyCoD in Near-RT-RIC}}
    \label{fig:ORAN}
\end{figure}

{\bf O-RAN Integration:}
Figure~\ref{fig:ORAN} shows the framework integrating PolyCoD within the Near-RT RIC of O-RAN architecture. 
It falls under the Conflict Management System (CMS), which comprises a Monitoring component for tracking KPIs and service violations; a Conflict Detection Controller (CDC) for detecting/classifying conflicts, and a Conflict Mitigation Controller (CMC) for resolving them. The CMS database stores recently changed parameters and relevant xApp–parameter–KPI relationships that serve as input to PolyCoD, which operates within CDC. PolyCoD detects and classifies conflicts, also identifies the involved xApps, parameters, and KPIs as root causes, then forwards them to the CMC for further mitigation strategies. 


{\bf Evaluation and Contribution} We implement PolyCoD in two ways. First, in Python, we rigorously evaluate PolyCoD on synthetically generated data, primarily to conduct a scalability study. Next, an automated MATLAB 5G Toolbox-based realistic simulation environment is developed for evaluation and real-time validation. 
We also compare PolyCoD with existing conflict detection models from recent work, such as \cite{del2025pacifista,wadud2026ai,zolghadr2025learning,shami2025ran}.
PolyCoD reports superior results in terms of conflict detection and classification performance; in particular, it provides a minimum of $4.60\%$ and a maximum of $36.96\%$ relative improvement in F1 score with respect to existing models~\cite{del2025pacifista,wadud2026ai,zolghadr2025learning,shami2025ran}. Furthermore, it achieves a relative improvement of $25.16\%-99.48\%$ in runtime compared to these methods.
The major contributions are summarized as follows:
\begin{itemize}
    \item We propose, PolyCoD, a novel holistic algorithmic approach for detecting all three types of conflicts in O-RAN. This is the first work to efficiently model interactions among xApps, parameters, and KPIs in two-level hypergraphs and graphs, and then perform systematic matrix operations to accurately detect and classify conflicts.
    
    \item Abiding by the strict real-time budget of Near-RT RIC, PolyCoD runs in polynomial time, making it practically deployable for large-scale dynamic O-RANs.
    
    \item We rigorously evaluate and validate it with Python-based synthetic and MATLAB 5G Toolbox-based realistic simulation setups. The scalability of PolyCoD is demonstrated by considering up to $1$K xApps, $8$K parameters, and $600$ KPIs, thereby establishing its efficacy and applicability. 
    
    \item A comprehensive comparative study w.r.t baseline models used in recent works, such as \cite{del2025pacifista,wadud2026ai,zolghadr2025learning, shami2025ran}, shows that PolyCoD achieves better conflict detection while offering significantly lower runtime than these models.
\end{itemize}

The rest of the paper is structured as follows. Section~\ref{sec:back} provides relevant background. Section~\ref{sec:proposed_method_xapp_conflict} describes PolyCoD. Section~\ref{sec:result} discusses experimental results. Section~\ref{sec:relwork} presents related works. Finally, Section~\ref{sec:conc} concludes the paper.


%% file: 3_back.tex
\section{Background\label{sec:back}} 
This section provides a brief overview of xApps, types of conflicts among them, and basics of graphs and hypergraphs. 

\subsection{xApps in O-RAN}
\begin{figure}[h]
    \centering
    \begin{minipage}[t]{0.56\columnwidth}
        \centering
        \includegraphics[
            width=\linewidth,
            height=6.2cm,
            keepaspectratio
        ]{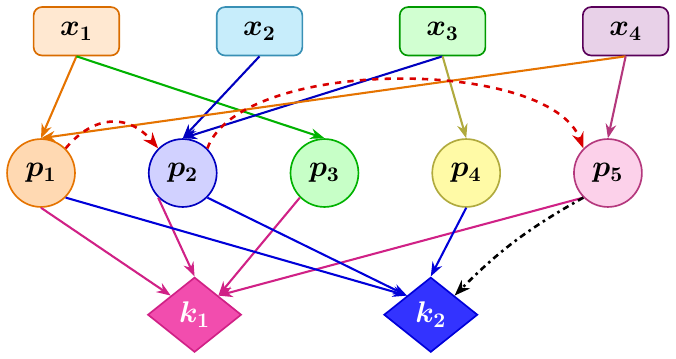}
        \caption{{\small Relationship among xApps, parameters, and KPIs}}
        \label{fig:xAppParameterKPI}
    \end{minipage}
    \hfill
    \begin{minipage}[t]{0.42\columnwidth}
        \centering
        \includegraphics[
            width=\linewidth,
            height=6cm,
            keepaspectratio
        ]{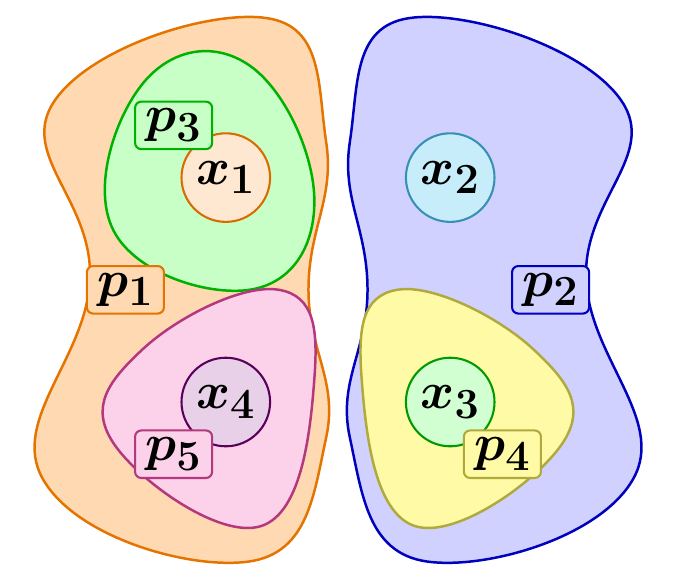}
        \caption{{\small Hypergraph for xApp--Parameter level}}
        \label{fig:hypergraph}
    \end{minipage}
\end{figure}

 In general, xApps hosted in the Near-RT RIC of O-RAN operate at the strict timing scale of \SI{10}{\milli\second} -- \SI{1}{\second}~\cite{polese2023understanding}.
The functionality of xApps is controlled by a set of {\em input control parameters}.  
For example, {\em traffic steering} (TS) xApp has one such parameter, {\em cell individual offset} (CIO). Parameters are generally associated with some {\em key performance indicators} (KPIs) that provide measurable and interpretable metrics of network behavior. Therefore, any changes to the parameters may affect the underlying KPIs; e.g., in TS xApp, the parameter CIO is associated with the KPI {\em handover success rate}. Figure.~\ref{fig:xAppParameterKPI} depicts the relationship among xApps, parameters, and KPIs. Here, xApp $x_1$ has parameters $\{p_1, p_2, p_3\}$, where $p_1$ and $p_3$ are associated with the KPI $k_1$. On the other hand, the parameter $p_2$  is associated with the KPI $k_2$.

\subsection{Conflicts among xApps}
While xApps enable flexible, autonomous network optimization, they also introduce the possibility of conflicting control decisions due to the concurrent operation of multiple xApps with different applications and opposing optimization objectives. 
According to the O-RAN Alliance technical specification~\cite{ORAN_RICARCH_2025}, there are three types of conflicts:  \textit{direct}, \textit{indirect}, and \textit{implicit conflict}, which we consider in this work. 

 A {\bf direct conflict} occurs when multiple xApps attempt to modify a common network parameter simultaneously. For example, in Figure~\ref{fig:xAppParameterKPI}, xApps $x_2$ and $x_3$ can create a conflict: since both xApps operate on parameter $p_2$, their control actions may interfere with each other.
 In practice, one such example is that one xApp can increase transmission power to improve network coverage, whereas another can decrease it to reduce interference or energy consumption. These decisions are conflicting because both control actions update the same parameter simultaneously.

 An \textbf{indirect conflict} occurs when multiple xApps act on different parameters that affect the same KPI, thereby indirectly impacting one another. In this case, the conflict occurs at the KPI level rather than the parameter level because the control actions affect the same KPI. For example, in Figure~\ref{fig:xAppParameterKPI}, xApps $x_1$ and $x_3$ can cause an indirect conflict because they affect KPI $k_1$ through parameters $p_1$ and $p_2$, respectively. In reality, one xApp might change the antenna tilt, while another adjusts the transmission power. Despite controlling different parameters, these xApps affect the same KPIs, such as signal quality and handover performance. 

 Unlike direct and indirect conflicts, {\bf implicit conflict} is a runtime event that occurs primarily because of two reasons: i) a KPI gets suddenly affected by a parameter, ii) a hidden relationship emerges between parameters dynamically at runtime. While the first reason leads to some {\em new indirect conflicts}, the second one leads to {\em new direct conflicts}, as the outcome of this runtime event.  In the paper, we call these newly created conflicts {\em implicit conflict of type indirect} and {\em implicit conflict of type direct}, respectively.
 For example, in Figure~\ref{fig:xAppParameterKPI}, KPI $k_2$ gets affected by the parameter $p_5$ at runtime (marked by dashed edges). This can trigger xApps $x_4$ and $x_3$ to create a new indirect conflict between them, as they affect KPI $k_2$ via parameters $p_4$ and $p_5$, respectively.
 In practice, one xApp minimizes energy consumption by modifying the cell-activation state, while another maximizes resource utilization by assigning network slices to available cells. In the predefined parameter-KPI relationship, the cell-activation parameter is not explicitly associated with the throughput KPI. During runtime, the energy-saving xApp deactivates one or more cells, reducing the available network capacity. Meanwhile, the resource-allocation xApp assigns additional traffic to the remaining active cells. The increased traffic load may exceed the available resources, resulting in degraded user throughput. Although the cell-activation parameter is not explicitly linked to throughput, its runtime modification indirectly degrades throughput through a hidden dependency, resulting in an implicit conflict of type indirect.

Rapid identification of conflicts is crucial for maintaining seamless network performance and enhancing service availability. 
Direct conflicts are detected by analyzing the parameter-level overlap of xApps. However, indirect and implicit conflicts remain underexplored in the existing O-RAN-based literature. Moreover, the strict timing constraints of the Near-RT RIC make conflict detection challenging, particularly in dynamic O-RAN environments.

\subsection{Graph and Hypergraph} 

A graph is defined as a set of vertices and edges,
$G=(\mathcal{V},\mathcal{E})$,
where each edge connects two vertices, i.e.,
$(v_i,v_j)\in \mathcal{E}$, for some $v_i,v_j\in\mathcal{V}$.
For a directed graph, the ordered pair $(v_i,v_j)$ represents a directed edge from $v_i$ to $v_j$.
A graph having $n$ vertices is represented using an \emph{adjacency matrix} of the form:
$A\in\{0,1\}^{n\times n}$,
where $A[i,j]=1$ 
if $(v_i,v_j)\in\mathcal{E}$, and $A[i,j]=0$ otherwise.

A hypergraph is defined as a set of vertices and hyper-edges, 
$\mathcal{H}=(\mathcal{V'},\mathcal{E'})$,
where each hyper-edge $e_j$ connects a subset of vertices, i.e, $e_j \subseteq \mathcal{V'}, ~\forall j$.
A hypergraph having $n$ vertices and $m$ hyper-edges, is represented using an {\em incidence matrix} of the form: $I \in \{0,1\}^{n \times m}$, where $ I[i,j] = 1 $ if the vertex $v_i$ is the member of edge $e_j$, i.e., $v_i\in e_j$. $ I[i,j] = 0 $ otherwise.

In our work, we use hypergraphs to model the relationship among xApps, parameters, and KPIs. Although a bipartite graph can also model these relationships, a hypergraph naturally captures many-to-many relationships among xApps, parameters, and KPIs, providing an intuitive and vivid representation of their complex interconnections.


%% file: 4_proposedmethod.tex
\section{PolyCoD -- The Proposed Method\label{sec:proposed_method_xapp_conflict}}

This section presents a detailed description of our proposed method, PolyCoD, for detecting and accurately classifying \emph{direct}, \emph{indirect}, and {\emph{implicit} conflicts among xApps. 

Consider the sets of $n$ xApps $\mathcal{X}=\{x_1,\dots,x_n\}$, $m$ parameters $\mathcal{P}=\{p_1,\dots,p_m\}$, and $q$ KPIs $\mathcal{K}=\{k_1,\dots,k_q\}$, where each xApp $x_i$ controls a subset of parameters in $\mathcal{P}$ and each parameter $p_j$ in associated with KPIs in $\mathcal{K}$. 
PolyCoD consists of three major steps as outlined below.

    \textbf{Hypergraph Construction:} At first, we construct a hypergraph to explain the relationship among xApps, parameters, and KPIs. In particular, the hypergraph has two levels. The first one models the relationship between xApps and parameters. The second one reflects the relationship between parameters and KPIs. Together, these two levels provide a structured representation of how xApps interact with parameters and indirectly with KPIs. However, the relationships among the parameters are captured by a graph. 

    
    \textbf{Active Parameters and xApps Identification :} In general, all parameters of an xApp may not be associated with a given KPI. The next step is to identify the set of \textit{active parameters} for each xApp for a given KPI, followed by identifying \textit{active xApps} with nonzero active parameters. For example, according to Figure \ref{fig:xAppParameterKPI}, for KPI $k_1$, xApp $x_1$ has the set of active parameters $\{p_1,p_3\}$, as $p_1$, $p_3$ are associated with $k_1$. Here, $x_1$ is an active xApp for $k_1$. 

\textbf{Conflict Detection:} PolyCoD detects three types of conflicts in two phases: {\em static phase} and {\em dynamic phase}. In the static phase, we develop a polynomial-time algorithm to detect \textit{direct} and \textit{indirect} conflicts for a given xApp–parameter–KPI relationship.
The dynamic phase handles runtime behavior,  encompassing the dependencies among parameters and KPIs that emerge at runtime; therefore, it is responsible for identifying {\em implicit conflicts}. In this phase, we also identify hidden active parameters that could lead to new direct conflicts.  For example, in Figure~\ref{fig:xAppParameterKPI}, xApp $x_2$ controls parameter $p_2$, which influences $p_4$ at runtime, then $p_4$ becomes a hidden active parameter of $x_2$ for KPI $k_1$.  
Once conflicts are detected, PolyCoD reports the involved xApps and parameters for each KPI as root causes. 

From a practical deployment perspective, PolyCoD’s static phase is executed once during initial deployment or when new xApps or parameters are added in O-RAN, which is infrequent in general (e.g., monthly event), whereas its dynamic phase runs periodically to accommodate runtime updates to xApps, parameters, and KPIs (e.g., in a $ms$ to $s$ range).
The following subsections provide a detailed description of these three steps. 

\subsection{\textbf{Hypergraph Construction}}
Let $\mathcal{H}_{XP}=(\mathcal{X},\mathcal{P})$ denote the xApp-parameter level of the hypergraph where xApps ($\mathcal{X}$) are vertices and hyperedges are parameters ($\mathcal{P}$). Thus, it captures which parameters are
controlled by which xApps. Similarly, $\mathcal{H}_{PK}=(\mathcal{P},\mathcal{K})$ denotes the parameter-KPI level, where parameters are vertices and KPIs ($\mathcal{K}$) form hyperedges, thereby modeling which KPIs are influenced by which parameters. 

\textit{Running Example:}
Following Figure~\ref{fig:xAppParameterKPI}, we construct a two-level
hypergraph, where the xApp-parameter level
$\mathcal{H}_{XP}$, is shown in Figure~\ref{fig:hypergraph}, with
$\mathcal{X}=\{x_1,x_2,x_3,x_4\}$ and
$\mathcal{P}=\{p_1,p_2,p_3,p_4,p_5\}$. Five hyperedges in $\mathcal{P}$ are:
$p_1=\{x_1,x_4\}$,
$p_2=\{x_2,x_3\}$,
$p_3=\{x_1\}$,
$p_4=\{x_3\}$, and
$p_5=\{x_4\}$.

\begin{wrapfigure}[8]{r}{0.35\columnwidth}
\vspace{-3mm}
\begin{minipage}{\linewidth}
\begin{tikzpicture}[scale=0.72]
\node at (-0.5,2.1) {$I_{XP}=$};
\matrix (m) [
    matrix of math nodes,
    left delimiter={[},
    right delimiter={]},
    row sep=2pt,
    column sep=3pt,
    nodes={
        inner sep=1pt,
        text=black
    }
] {
1 & 0 & 1 & 0 & 0 \\
0 & 1 & 0 & 0 & 0 \\
0 & 1 & 0 & 1 & 0 \\
1 & 0 & 0 & 0 & 1 \\
};
\draw[->,thick]
    ([yshift=8pt]m.north west)
    --
    ([yshift=8pt]m.north east);

\node at ([yshift=14pt]m.north) {$p_j$};
\draw[->,thick]
    ([xshift=-9pt]m.north west)
    --
    ([xshift=-9pt]m.south west);
\node[left=9pt]
    at ($(m.north west)!0.5!(m.south west)$)
    {$x_i$};
\end{tikzpicture}
\end{minipage}
\vspace{-4mm}
\end{wrapfigure}
We have the incidence matrix $I_{XP}$ corresponding to
$\mathcal{H}_{XP}$, where rows correspond to xApps, and columns to parameters.
Here, $I_{XP}[i,j]=1$, if the xApp $x_i$ controls the parameter
$p_j$. Similarly, for parameter-KPI level hypergraph
$\mathcal{H}_{PK}$, we get the incidence matrix $I_{PK}$.


\subsection{\textbf{{\textit{Active Parameters and xApps}
Identification}}}
\label{sec:active_param}

Let $r_x=I_{XP}[x,:]$ be the respective row for the xApp \(x\) in
$I_{XP}$, representing the parameters involved in $x$. For each KPI
\(k\in\{1,2,\dots,q\}\), the \(k\)-th column of the matrix \(I_{PK}\),
i.e., $c_k=I_{PK}[:,k]$ represents the parameters associated with the
KPI $k$. To determine the \textit{active parameters} that are
simultaneously controlled by \(x\) and associated with \(k\), an
elementwise logical AND operation between $r_x$ and $c_k$ is
performed, i.e., $a_{x,k}=r_x\wedge c_k^{\top}$. The logical AND
filters out the parameters present in both $r_x$ and $c_k$. Therefore,
$a_{x,k}$ contains the active parameters of \(x\) with respect to
$k$. We call $a_{x,k}$ as the \textit{active parameter vector} of
\(x\) for \(k\). If $a_{x,k}=\mathbf{0}$, i.e., a null vector, it
indicates that the xApp $x$ {\em has no influence} through any
parameter on the selected KPI $k$. Hence, \(x\) is
\textit{non-conflicting} for $k$ (which may not hold for other KPIs) and can be excluded from further analysis for conflict detection.

According to the running example in
Figure~\ref{fig:xAppParameterKPI}, for KPI $k_1$, $c_1^{\top}=[1\ 1\ 1\ 0\ 1]$ indicating parameters $p_1$,
$p_2$, $p_3$, and $p_5$ are associated with $k_1$, while $p_4$ is
not.
For xApp $x_1$, we have
$r_1=[1\ 0\ 1\ 0\ 0]$. The active parameters with respect to $k_1$
are obtained as
$a_{1,1}=r_1\wedge c_1^{\top}
=[1\ 0\ 1\ 0\ 0]\wedge[1\ 1\ 1\ 0\ 1]
=[1\ 0\ 1\ 0\ 0]$, i.e.,  $x_1$ has active parameters
$\{p_1,p_3\}$ for $k_1$. On the other hand, for xApp $x_3$, we have $r_3=[0\ 1\ 0\ 1\ 0]$, and its active parameter vector is computed as $a_{3,1}=r_3\wedge c_1^{\top}
=[0\ 1\ 0\ 1\ 0]\wedge[1\ 1\ 1\ 0\ 1]
=[0\ 1\ 0\ 0\ 0]$, i.e., $x_3$ has the active parameter
$\{p_2\}$ for $k_1$, out of its two parameters $p_2$ and $p_4$.
Similarly, we get active parameter vectors for $x_2$ and $x_4$ as $a_{2,1}=[0\ 1\ 0\ 0\ 0]$ and $a_{4,1}=[1\ 0\ 0\ 0\ 1]$, respectively.

The number of active parameters of the xApp \(x\) for the KPI \(k\)
is computed by summing the entries of \(a_{x,k}\); i.e.,
\begin{equation*}
A_p(x,k)=\sum_{i=1}^{m}a_{x,k}(i).
\end{equation*}
If $A_p(x,k)>0$, then \(x\) is declared as an {\em active xApp} for
\(k\), since it controls at least one parameter that affects $k$.
Accordingly, the set of active xApps for \(k\) is defined as
$\mathcal{X}_{k}\subseteq\mathcal{X}$ such that
$\mathcal{X}_{k}=\{x\in\mathcal{X}\mid A_p(x,k)>0\}$. If no xApp is
active for $k$, then $\mathcal{X}_{k}=\emptyset$.

As per our example in Figure~\ref{fig:xAppParameterKPI}, for KPI $k_1$, we find active xApps as follows. We obtain
$A_p(1,1)=\sum_{i=1}^{5}a_{1,1}(i)
=1+0+1+0+0=2$,
$A_p(2,1)=\sum_{i=1}^{5}a_{2,1}(i)
=0+1+0+0+0=1$,
$A_p(3,1)=\sum_{i=1}^{5}a_{3,1}(i)
=0+1+0+0+0=1$, and
$A_p(4,1)=\sum_{i=1}^{5}a_{4,1}(i)
=1+0+0+0+1=2$.
Therefore, $x_1$, $x_2$, $x_3$, and $x_4$ are active xApps for
$k_1$, and we get
$\mathcal{X}_{1}=\{x_1,x_2,x_3,x_4\}$. This indicates that all four
xApps influence KPI $k_1$ through their active parameters.

Note that all the xApps and parameters identified in $a_{x,k}$ and
$\mathcal{X}_k$ are involved in either direct or indirect conflicts.
Therefore, we use $a_{x,k}$ and $\mathcal{X}_k$ to detect conflicts
in the next step.


\subsection{\textcolor{black}{\textbf{Conflict Detection: Static Phase}}}
While the relationships between xApps and parameters are known by design, the relationships between parameters and KPIs may not always be known a priori. Existing works, such as~\cite{zolghadr2025learning,del2025pacifista}, provide methods to identify such unknown relationships. In this work, we focus on detecting and classifying conflicts among xApps for the known xApp--parameter and parameter--KPI relationships. Given such relationships, this phase detects direct and indirect conflicts as follows.

To identify and store the conflicting xApps, we use a conflict matrix
$C_k\in\{0,1\}^{n_k\times n_k}$, where
$n_k=|\mathcal{X}_k|$ is the number of active xApps for the KPI $k$.
Each entry, $C_k[i,j]$, indicates that the pair of active xApps
$(x_i,x_j)$ conflicts under \(k\). The conflict matrix is symmetric
in nature, as conflicts occur only between distinct xApps and the
conflict relation is symmetric, i.e.,
$C_k[i,j]=C_k[j,i]$, with $C_k[i,i]=0$. Therefore, it is
sufficient to evaluate only the upper triangular portion of the
matrix, where $1\leq i<j\leq n_k$. The conflict detection steps are
as follows.

\subsubsection{Find Common Active Parameters}

For each pair of active xApps $(x_i,x_j)$, we identify the respective
active parameter vectors, $a_{x_i,k}$ and $a_{x_j,k}$. Then we do a
dot product on $a_{x_i,k}$ and $a_{x_j,k}$, i.e.,
$d_{ijk}=a_{x_i,k}\cdot a_{x_j,k}$. This quantity measures the
number of common parameters that are simultaneously active for both
xApps $x_i$ and $x_j$ under the KPI $k$.

As per our example, for KPI
$k_1$, the active parameter vectors obtained for four active xApps, are
$a_{1,1}=[1\ 0\ 1\ 0\ 0]$,
$a_{2,1}=[0\ 1\ 0\ 0\ 0]$,
$a_{3,1}=[0\ 1\ 0\ 0\ 0]$, and
$a_{4,1}=[1\ 0\ 0\ 0\ 1]$. Now, with them, we get six active xApp pairs, having $d_{121}
=[1\ 0\ 1\ 0\ 0]\cdot[0\ 1\ 0\ 0\ 0]=0$,
$d_{131}
=[1\ 0\ 1\ 0\ 0]\cdot[0\ 1\ 0\ 0\ 0]=0$,
$d_{141}
=[1\ 0\ 1\ 0\ 0]\cdot[1\ 0\ 0\ 0\ 1]=1$,
$d_{231}
=[0\ 1\ 0\ 0\ 0]\cdot[0\ 1\ 0\ 0\ 0]=1$,
$d_{241}
=[0\ 1\ 0\ 0\ 0]\cdot[1\ 0\ 0\ 0\ 1]=0$, and
$d_{341}
=[0\ 1\ 0\ 0\ 0]\cdot[1\ 0\ 0\ 0\ 1]=0$, respectively.

The value $d_{141}=1$ indicates that xApps $x_1$ and $x_4$ share the common active parameter $p_1$ as $a_{1,1}$ and
$a_{4,1}$ both have $1$ at their first position. Similarly, $d_{231}=1$ shows that xApps $x_2$ and $x_3$ share the active parameter $p_2$. However, $d_{121}=d_{131}=d_{241}=d_{341}=0$ indicates that the corresponding xApp pairs do not share any active parameter for KPI $k_1$.

\subsubsection{Detect Pairwise Conflict}

The upper triangular entries of the conflict matrix are determined as,

\begin{equation*}
C_k[i,j]
=
\begin{cases}
1, & \text{if }d_{ijk}\geq 1,\\
0, & \text{if }d_{ijk}=0,
\end{cases}
\quad\text{for }i<j.
\end{equation*}

This indicates that if $x_i$ and $x_j$ have at least one common
active parameter, then a direct conflict exists between them. If the
dot product is zero, it indicates that no common active parameter is
shared by those xApps. Nonetheless, the xApps remain active since
they satisfy $A_p(x,k)>0$, and both still influence the same KPI
through different active parameters, indicating an indirect conflict
between them.

According to our running example, for KPI $k_1$, we obtain non zero dot product values for $d_{141}$ \& $d_{231}$, indicating that xApp pairs ($x_1$,$x_4$) and ($x_2$,$x_3$) leads to direct conflicts. 
However, $d_{121}=0$ and $d_{131}=0$ indicate that $x_1$ does not share a common active parameter with either $x_2$ or $x_3$. Since $A_p(1,1)=2$, $A_p(2,1)=1$, and $A_p(3,1)=1$, xApps $x_1$, $x_2$, $x_3$ remain active for KPI $k_1$ but they influence it through different active parameters. Therefore, the pairs $(x_1,x_2)$ and $(x_1,x_3)$ have indirect conflicts. The similar fact holds for the pairs ($x_2$,$x_4$) and ($x_3$,$x_4$) as  $d_{241}=d_{341}=0$ but $A_p(2,1)=A_p(3,1)=1$ and $A_p(4,1)=2$.
Hence, a zero dot product between two active parameter vectors correctly reflects the presence of an indirect conflict.

\subsubsection{Repeat for All KPIs}

The above procedure is repeated for each KPI
$k_i,\ i=1,2,\dots,q$, resulting in a collection of KPI-specific
conflict matrices,
$\{C_{k_1},C_{k_2},\dots,C_{k_q}\}$, where each matrix
$C_{k_i}$ captures the pairwise conflicts between active xApps
associated with KPI $k_i$.
\begingroup
As per our running example,
$n_1=|\mathcal{X}_{k_1}|=4$. Among the six pairs of active xApps,
$(x_1,x_4)$ and $(x_2,x_3)$ have direct conflicts, while
$(x_1,x_2)$, $(x_1,x_3)$, $(x_2,x_4)$, and $(x_3,x_4)$ have
indirect conflicts. The resulting conflict matrix is given below.

\begin{wrapfigure}[8]{r}{0.4\columnwidth}
\vspace{-6mm}
\begin{minipage}{\linewidth}
\centering
\begin{tikzpicture}[scale=0.52]
\matrix (m) [
    matrix of math nodes,
    left delimiter={[},
    right delimiter={]},
    row sep=2pt,
    column sep=3pt,
    nodes={
        inner sep=1.5pt,
        text=black,
        minimum width=.6em,
        minimum height=.6em
    }
] {
0 & |[fill=green!20]| 0 & |[fill=green!20]| 0 & |[fill=green!20]| 1 \\
0 & 0 & |[fill=green!20]| 1 & |[fill=green!20]| 0 \\
0 & 1 & 0 & |[fill=green!20]| 0 \\
1 & 0 & 0 & 0 \\
};
\node[left=2pt] at (m.west) {$C_{k_1}=$};
\end{tikzpicture}
\end{minipage}
\vspace{-3.5mm}
\end{wrapfigure}
Here, entries with $1$ represent direct conflicts, while those with $0$ represent indirect conflicts between distinct active xApps.

\endgroup

Thus, the method first filters active parameters for each KPI, then identifies active xApps operating on them, and finally detects and classifies conflicts by determining how parameters overlap between active xApp pairs. This enables structured KPI-wise analysis of direct and indirect conflicts. The method is outlined in Algorithm~\ref{algo:CD}.

\SetCommentSty{textgray}
\newcommand{\textgray}[1]{\textcolor{gray}{#1}}

\begin{algorithm}[htbp]
\caption{Conflict Detection -- Static Phase}
\label{algo:CD}
\KwIn{$I_{XP}\in\{0,1\}^{n\times m},\; I_{PK}\in\{0,1\}^{m\times q}$}
\KwOut{Conflict matrices $\{C_{k_1},C_{k_2},\dots,C_{k_q}\}$}

\For{each KPI index $k \in \{1,\dots,q\}$}{
    $c_k \gets k\text{-th column of } I_{PK}$\;

    $\mathcal{X}_{k} \gets [\,]$ \tcp*[r]{active xApps for $k$}\
    $\mathcal{A}_{p} \gets [\,]$ \tcp*[r]{active parameter vectors for $k$}\
    \For{each xApp index $x \in \{1,\dots,n\}$}{
        $r_x \gets x\text{-th row of } I_{XP}$\;
        $a_{x,k} \gets r_x \land c_k^{\top}$ \tcp*[r]{element-wise AND operation }\
        $A_p(x,k) \gets \sum_{i=1}^{m} a_{x,k}(i)$\;
        
       \If{$A_p(x,k) > 0$}{
            \textbf{Insert} $x$\text{-th xApp into} $\mathcal{X}_{k}$\;
            \textbf{Insert} $a_{x,k}$ into $\mathcal{A}_{p}$\;
        }
        \Else{
            \textbf{Report} ``The xApp is not conflicting with others for this KPI''\;} 
        }

    \If{$\mathcal{X}_{k} = \emptyset$}{
        \textbf{Report} ``No active xApps exists for this KPI''\; 
    }
    \Else{
        $n_k \gets |\mathcal{X}_{k}|$\;
        Initialize $C_k \gets \mathbf{0}_{n_k\times n_k}$\;
        
        \For{$i \gets 1$ \KwTo $n_k-1$}{
            \For{$j \gets i+1$ \KwTo $n_k$}{
                $d_{ijk} \gets \mathcal{A}_{p}[i]\cdot \mathcal{A}_{p}[j]$\;
                
                \If{$d_{ijk} \geq 1$}{
                    $C_k[i,j] \gets 1$\;
                    \textbf{Report} ``Direct conflict''\;
                }
                \Else{
                    $C_k[i,j] \gets 0$\;
                    \textbf{Report} ``Indirect conflict''\;
                }
            }
        }
    }
}
\end{algorithm}

\textbf{Algorithm Explanation:} 
The algorithm takes two incidence matrices, $I_{XP}\in\{0,1\}^{n\times m}$ and $I_{PK}\in\{0,1\}^{m\times q}$, as input.
The output is the collection of conflict matrices $\{C_{k_1}, C_{k_2},\dots, C_{k_q}\}$. 

In \textbf{Line~1}, Algorithm~\ref{algo:CD} iterates over
each KPI index $k\in\{1,\dots,q\}$ to detect conflicts. 
In \textbf{Lines~2--4}, first it extracts the $k$-th column of $I_{PK}$ in $c_k$. Then, two empty lists $\mathcal{X}_{k}$ and $\mathcal{A}_{P}$ are initialized to store the active xApps and active parameter vectors, respectively.
For the KPI index $k$, in~\textbf{Lines~5--8}, it first computes the active parameter vector $a_{x,k}$, then the number of active parameters $A_p(x,k)$, for each xApp index $x$. 
If $A_p(x,k)>0$, then in~\textbf{Lines~9--11}, it declares $x$-th xApp as active for the $k$-th KPI, and insert it into $\mathcal{X}_k$, and the corresponding active parameter vector $a_{x,k}$ into $\mathcal{A}_P$. 

In \textbf{Line~12--13}, it checks how many active xApps there are for that KPI. If $\mathcal{X}_k=\emptyset$, then no xApp influences that KPI via any parameter, and the algorithm reports this. 
Next, in \textbf{Lines~14--16}, the number of active xApps is stored in $n_k$, and the conflict matrix $C_k$ is initialized as a null matrix. 
In \textbf{Lines~17--25}, 
for each active xApp pair, the common active parameter is calculated in $d_{ijk}$ by doing a dot product of respective active parameter vectors stored in $\mathcal{A}_p$. If $d_{ijk}\geq 1$, then two active xApps have at least one common active parameter; therefore, a direct conflict is detected, and the corresponding matrix entry is set to 1, i.e., $C_k[i,j]=1$. If $d_{ijk}=0$, then the pair has an indirect conflict; hence, $C_k[i,j]=0$. Now, we prove the correctness of Algorithm~\ref{algo:CD}.

\begin{theorem}[Correctness]
Given $I_{XP}\in\{0,1\}^{n\times m}$ and
$I_{PK}\in\{0,1\}^{m\times q}$, Algorithm~\ref{algo:CD} always detects direct and indirect conflicts among xApps for each KPI, if there is any. 
\end{theorem}

\begin{proof}
For each KPI index $k$, Algorithm~\ref{algo:CD} extracts $c_k$, the set of parameters associated with the $k$-th KPI. For each $x$, it takes row $r_x$ from $I_{XP}$ and computes active parameter vector $a_{x,k}$.
The Algorithm~\ref{algo:CD} then computes $A_p(x,k)$. If $A_p(x,k)>0$, then the $x$-th xApp controls at least one parameter that affects the $k$-th KPI, and therefore the $x$-th xApp gets correctly included in the active xApp set $\mathcal{X}_k$. If $A_p(x,k)=0$, then it has no active parameter for $k$. This is a non-conflicting scenario, and Algorithm~\ref{algo:CD} correctly handles it by stopping further execution for that xApp. 

For two active xApps $x_i$ and $x_j$ in $\mathcal{X}_k$, Algorithm~\ref{algo:CD} 
checks if they share at least one common active parameter for the same KPI by computing the non-zero dot product of their active parameter vectors. Therefore, if a direct conflict exists, Algorithm~\ref{algo:CD} detects and classifies it correctly. 
If the dot product is zero but both xApps belong to $\mathcal{X}_k$, this indicates they have active parameters for the KPI. In case of a non-conflicting scenario, there would not be any common active parameter; hence, xApps would not belong to $\mathcal{X}_k$. Therefore, in the case of a zero dot product, the xApp pair must correspond to an indirect conflict. Algorithm~\ref{algo:CD} thus correctly detects and classifies indirect conflict. 
As Algorithm~\ref{algo:CD} runs for every KPI and explores xApps pairs, no valid conflict can be missed. Therefore, Algorithm~\ref{algo:CD} is both complete and sound, which proves correctness.
\end{proof}

\textbf{Complexity Analysis of Algorithm~\ref{algo:CD}}: We consider $n$ xApps, $m$ parameters, and $q$ KPIs in Algorithm~\ref{algo:CD}. For each KPI, Algorithm~\ref{algo:CD} examines all $n$ xApps, where for each xApp, it performs an element-wise logical AND operation over $m$ parameters to find the active parameter vector. Then it computes the number of active parameters by summing the vector's elements. This step requires $O(nm)$ time for each KPI.
Next, it compares each pair of active xApps by doing a dot product of their active parameter vectors, which takes $O(m)$ time. There are at most $O(n_k^2)$ such pairs; therefore, the pairwise conflict detection step requires $O(n_k^2m)$ time for each KPI.
The total time complexity then becomes $O(nm+n_k^2m)$. Since $n_k\leq n$, the worst-case time complexity is $O(nm+n^2m) = O(n^2m)$.
Repeating the same for all $q$ KPIs, the overall worst-case time complexity becomes $O(n^2mq)$.
\begin{figure*}[t]
    \centering
    \includegraphics[
        width=0.97\textwidth
    ]{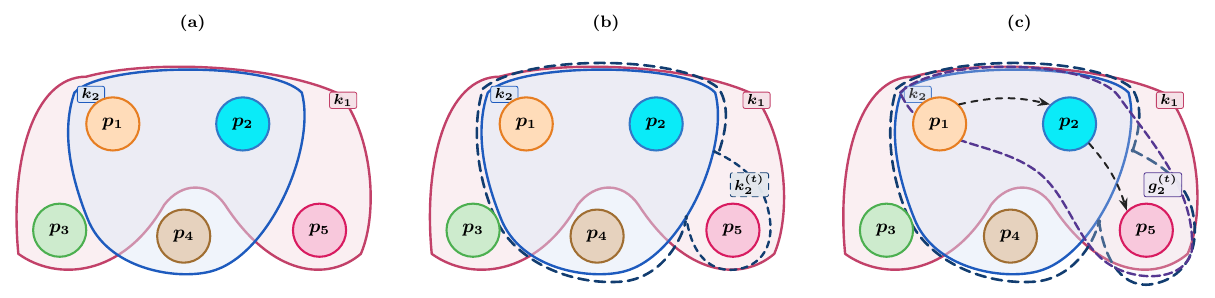}
    \caption{Static and dynamic parameter--KPI hypergraph
    representations: (a) Static parameter--KPI level hypergraph;
    (b) Dynamic parameter--KPI relation without parameter--parameter dependencies; and (c) Dynamic parameter--KPI relation with parameter--parameter dependencies.}
    \label{fig:parameter_kpi_runtime_hypergraph}
\end{figure*}

\subsection{\textbf{Conflict Detection: Dynamic Phase}}
This phase correctly detects and classifies implicit conflicts that arise dynamically at runtime, because of two major reasons:  i) when a KPI gets suddenly affected by a parameter, and or ii) when a hidden relationship emerges between parameters. 

We use the incidence matrix $I_{PK}^{t}\in\{0,1\}^{m\times q}$ to capture the parameter--KPI relationship appeared at time $t$, where $I_{PK}^{t}[j,k]=1$ indicates that parameter $p_j$ dynamically influences KPI $k$ at time $t$. To express the hidden relationships among parameters that emerge at time $t$, we use the adjacency matrix $A_{PP}^{t}\in\{0,1\}^{m\times m}$, where $A_{PP}^{t}[i,j]=1$ indicates that parameter $p_i$ influences parameter $p_j$ at time $t$. Figure~\ref{fig:parameter_kpi_runtime_hypergraph}(a) shows the static parameter--KPI relationship for our running example. Let us assume that at runtime, suddenly $p_5$ starts influencing KPI $k_2$, as illustrated in Figure~\ref{fig:parameter_kpi_runtime_hypergraph}(b). Hence, the updated hyperedge $k_2^{t}$ now will be $\{p_1,p_2,p_4,p_5\}$, as marked by dashed edge in Figure~\ref{fig:parameter_kpi_runtime_hypergraph}(b). This change will be also reflected in the incidence matrix $I_{PK}^{t}$, with $I_{PK}^{t}[5,2]=1$. Now, conjoining it with the original (i.e., static) parameter--KPI relationships at time $t$, the effective parameter--KPI incidence matrix becomes $I_{PK}\vee I_{PK}^{t}$. 
Figure~\ref{fig:parameter_kpi_runtime_hypergraph}(c) shows the dynamic changes in the parameter--parameter relationships. One parameter may influence another, and these parameter--parameter dependencies may form one-hop or multi-hop paths (reflecting transitive closure) terminating at a dynamic parameter--KPI relationship. In Figure~\ref{fig:parameter_kpi_runtime_hypergraph}(c), the dynamically created parameter--parameter relations, i.e., $p_1\rightarrow p_2$ and $p_2\rightarrow p_5$, are shown as dashed edges. Now, considering the newly created relation between $p_5$ and $k_2$ (as shown in Figure~\ref{fig:parameter_kpi_runtime_hypergraph}(b)), parameters $p_1$, $p_2$, and $p_5$ can influence $k_2$ either directly through $p_5\dashrightarrow k_2$; or through the one-hop path, $p_2\rightarrow p_5\dashrightarrow k_2$; or through the two-hop path, $p_1\rightarrow p_2\rightarrow p_5\dashrightarrow k_2$.
Hence, proper identification of transitive dependencies among parameters is important for detecting implicit conflicts. 

For each KPI $k$, we construct an implicit conflict matrix $C_k^{t}\in\{0,1\}^{n_k\times n_k}$, where $n_k$ is the number of active xApps associated with KPI $k$ at time $t$. Each upper-triangular entry $C_k^{t}[i,j]$ encodes the implicit-conflict type for the active xApp pair $(x_i,x_j)$ with respect to KPI $k$ at time $t$: $C_k^{t}[i,j]=1$ represents an implicit conflict of type direct, whereas $C_k^{t}[i,j]=0$ represents an implicit conflict of type indirect. Next, we describe the conflict-detection steps in detail.

\subsubsection{\textbf{ Runtime Parameter Reachability}}
We start by identifying dynamically created dependencies among parameters. As mentioned above, we use the adjacency matrix $A_{PP}^{t}$ for this purpose. In general, the matrix exponential $A^{d}$ holds $d$-hop path information of a graph, where $A$ is the corresponding adjacency matrix. Hence, in our case, $\left(A_{PP}^{t}\right)^{d}$ holds the $d$-hop path information among the parameters. To capture all zero-hop, one-hop, and multi-hop path relations, we define the parameter reachability matrix as follows:
\[
R_{PP}^{t}
=
I_m\vee A_{PP}^{t}
\vee\left(A_{PP}^{t}\right)^2
\vee\cdots\vee
\left(A_{PP}^{t}\right)^{m-1}
.\]
Here, $I_m$ is the $m\times m$ identity matrix, and $\vee$ denotes the element-wise Boolean OR operator. The entry $R_{PP}^{t}[i,j]=1$ indicates that parameter $p_j$ is reachable from parameter $p_i$ through either a zero-hop, one-hop, or multi-hop path. The identity matrix is included because a parameter may directly affect a KPI without passing through another parameter.

As per our running example shown in Figure~\ref{fig:parameter_kpi_runtime_hypergraph}(c), for $k_2$, the dynamically created parameter--parameter relations are $p_1\rightarrow p_2$ and $p_2\rightarrow p_5$. Therefore, $A_{PP}^{t}$ reflects the one-hop paths between $p_1$ and $p_2$, and between $p_2$ and $p_5$, whereas $\left(A_{PP}^{t}\right)^2$ holds the two-hop path between $p_1$ and $p_5$, i.e., $p_1\rightarrow p_2\rightarrow p_5$. Since no path longer than two hops exists in this example, $R_{PP}^{t}=I_5\vee A_{PP}^{t}\vee\left(A_{PP}^{t}\right)^2$, as shown below. 
\begin{equation*}
\resizebox{\columnwidth}{!}{$
\setlength{\arraycolsep}{2pt}
\renewcommand{\arraystretch}{0.85}
A_{PP}^{t}=
\begin{bmatrix}
0&1&0&0&0\\
0&0&0&0&1\\
0&0&0&0&0\\
0&0&0&0&0\\
0&0&0&0&0
\end{bmatrix}
\quad
\left(A_{PP}^{t}\right)^2=
\begin{bmatrix}
0&0&0&0&1\\
0&0&0&0&0\\
0&0&0&0&0\\
0&0&0&0&0\\
0&0&0&0&0
\end{bmatrix}
\quad
R_{PP}^{t}=
\begin{bmatrix}
1&1&0&0&1\\
0&1&0&0&1\\
0&0&1&0&0\\
0&0&0&1&0\\
0&0&0&0&1
\end{bmatrix}
$}
\end{equation*}


\subsubsection{\textbf{Recognizing Influential Parameters}}
Similar to the case of static parameter--KPI relationship, the $k$-th column of $I_{PK}^{t}$, i.e., $c_k^{t}=I_{PK}^{t}[:,k]$, represents the parameters having a direct dynamic relationship with $k$, at time $t$. To include all the reachable parameters involved in the dynamic relationship with KPI $k$, at time $t$, we do the Boolean matrix multiplication 
$ g_k^{t}
=
\operatorname{BMM}\!\left(R_{PP}^{t},c_k^{t}\right).$
The entry $g_k^{t}(i)=1$ indicates that parameter $p_i$ can influence KPI $k$ directly or via one-hop or multi-hop parameter path. Thus, $g_k^{t}$ includes all parameters that can dynamically influence KPI $k$.

 According to the example in Figure~\ref{fig:parameter_kpi_runtime_hypergraph}(a), for KPI $k_2$, the static parameter--KPI vector is $c_2^{\top}=[1\ 1\ 0\ 1\ 0]$. This means that $p_1$, $p_2$, and $p_4$ affect $k_2$ originally. Now, because of the sudden relation between $p_5$ and $k_2$, as shown in Figure~\ref{fig:parameter_kpi_runtime_hypergraph}(c), the dynamic parameter--KPI vector becomes $(c_2^{t})^{\top}=[0\ 0\ 0\ 0\ 1]$. Consequently, we get $g_2^{t}=\operatorname{BMM}\!\left(R_{PP}^{t},c_2^{t}\right)$, i.e.,  
\begin{equation*}
\setlength{\arraycolsep}{2pt}
\renewcommand{\arraystretch}{0.85}
g_2^{t}
=
\operatorname{BMM}\!\left(
\begin{bmatrix}
1&1&0&0&1\\
0&1&0&0&1\\
0&0&1&0&0\\
0&0&0&1&0\\
0&0&0&0&1
\end{bmatrix},
\begin{bmatrix}
0\\
0\\
0\\
0\\
1
\end{bmatrix}
\right)
=
\begin{bmatrix}
1\\
1\\
0\\
0\\
1
\end{bmatrix}.
\end{equation*}
This indicates that $p_1$, $p_2$, and $p_5$ can dynamically influence $k_2$, in particular, via the paths: $p_1\rightarrow p_2\rightarrow p_5\dashrightarrow k_2$, $p_2\rightarrow p_5\dashrightarrow k_2$, and $p_5\dashrightarrow k_2$.

\subsubsection{\textbf{Identify Active Parameters and xApps}}

Let $r_x=I_{XP}[x,:]$ be the respective row for the xApp $x$ in $I_{XP}$, representing the parameters involved in $x$. For each KPI $k$, the vector $g_k^{t}$ represents the parameters that can dynamically influence KPI $k$. To determine the \textit{active parameters} that are simultaneously controlled by $x$ and can dynamically influence $k$, an element-wise logical AND operation between $r_x$ and $g_k^{t}$ is performed, i.e., $u_{x,k}^{t}=r_x\wedge\left(g_k^{t}\right)^{\top}$. The logical AND filters out parameters that are present in both $r_x$ and $g_k^{t}$. Therefore, $u_{x,k}^{t}$ contains the active parameters of $x$ with respect to $k$ at time $t$. We call $u_{x,k}^{t}$ the \textit{active parameter vector} of $x$ for $k$ at time $t$. If $u_{x,k}^{t}=\mathbf{0}$, i.e., a null vector, then xApp $x$ has no influence on the selected KPI $k$ through the considered dynamic parameter--KPI relation and can be excluded from further implicit conflict analysis for $k$. The number of active parameters is computed as $U_p^{t}(x,k)=\sum_{\ell=1}^{m}u_{x,k}^{t}(\ell)$. If $U_p^{t}(x,k)>0$, then $x$ is declared an \textit{active xApp} for KPI $k$ at time $t$. Accordingly, the set of active xApps, at time $t$, is denoted by $\mathcal{X}_k^{t}=\{x\in\mathcal{X}\mid U_p^{t}(x,k)>0\}$.

Consider KPI $k_2$ in Figure~\ref{fig:parameter_kpi_runtime_hypergraph}(c), for $x_2$, the xApp--parameter vector is $r_2=[0\ 1\ 0\ 0\ 0]$. Its active parameter vector, for KPI $k_2$, is $u_{2,2}^{t}=r_2\wedge(g_2^{t})^{\top}=[0\ 1\ 0\ 0\ 0]\wedge[1\ 1\ 0\ 0\ 1]=[0\ 1\ 0\ 0\ 0]$. Thus, $x_2$ has the active parameter $\{p_2\}$ that dynamically affects $k_2$ through the path: $x_2\rightarrow p_2\rightarrow p_5\dashrightarrow k_2$.

For $x_4$, the xApp--parameter vector is $r_4=[1\ 0\ 0\ 0\ 1]$. Its active parameter vector, for KPI $k_2$, is $u_{4,2}^{t}=r_4\wedge(g_2^{t})^{\top}=[1\ 0\ 0\ 0\ 1]\wedge[1\ 1\ 0\ 0\ 1]=[1\ 0\ 0\ 0\ 1]$. Thus, $x_4$ has the active parameters $\{p_1,p_5\}$ which dynamically affect $k_2$ through the paths: $x_4\rightarrow p_1\rightarrow p_2\rightarrow p_5\dashrightarrow k_2$ and $x_4\rightarrow p_5\dashrightarrow k_2$.

The number of active parameters for $x_2$ is $U_p^{t}(x_2,k_2)=\sum_{\ell=1}^{5}u_{2,2}^{t}(\ell)=1$, while for $x_4$ it is $U_p^{t}(x_4,k_2)=\sum_{\ell=1}^{5}u_{4,2}^{t}(\ell)=2$. Since both the values are greater than zero, $x_2$ and $x_4$ are active xApps for KPI $k_2$ at time $t$.

\subsubsection{\textbf{Detect Implicit Conflict}}

For each pair of active xApps $(x_i,x_j)$, their active parameter vectors $u_{x_i,k}^{t}$ and $u_{x_j,k}^{t}$ are identified. The parameter overlap between the two xApps is computed as $d_{ijk}^{t}=u_{x_i,k}^{t}\cdot u_{x_j,k}^{t}$. If $d_{ijk}^{t}>0$, then these two xApps share at least one active parameter at time $t$. Therefore, when $d_{ijk}^{t}>0$, PolyCoD declares an implicit conflict of type direct. In contrast, if both xApps are active for the same KPI through the dynamic parameter--KPI relation but $d_{ijk}^{t}=0$, then they influence that KPI through different active parameters, and PolyCoD declares an implicit conflict of type indirect.
Therefore, the upper triangular entries of the implicit conflict matrix are determined as
\begin{equation*}
C_k^{t}[i,j]
=
\begin{cases}
1, & \text{if } d_{ijk}^{t}>0,\\[1mm]
0, & \text{if } d_{ijk}^{t}=0,
\end{cases}
\qquad 1\leq i<j\leq n_k.
\end{equation*}
This decision rule first verifies that both xApps influence the same KPI through the dynamic parameter--KPI relation, and then checks whether their active parameters are different. Therefore, a zero dot product is interpreted as an implicit conflict of type indirect only when both xApps are already established as active for the same KPI.

Consider KPI $k_2$ in Figure~\ref{fig:parameter_kpi_runtime_hypergraph}(c). The active parameter vectors of $x_2$ and $x_4$ for KPI $k_2$ are $u_{2,2}^{t}=[0\ 1\ 0\ 0\ 0]$ and $u_{4,2}^{t}=[1\ 0\ 0\ 0\ 1]$. Their dot product is $d_{242}^{t}=u_{2,2}^{t}\cdot u_{4,2}^{t}=[0\ 1\ 0\ 0\ 0]\cdot[1\ 0\ 0\ 0\ 1]=0\times1+1\times0+0\times0+0\times0+0\times1=0$.
Although the dot product is zero, xApps $x_2$ and $x_4$ dynamically affect the same KPI $k_2$ via the paths: $x_2\rightarrow p_2\rightarrow p_5\dashrightarrow k_2$ and $x_4\rightarrow p_1\rightarrow p_2\rightarrow p_5\dashrightarrow k_2$ $|$ $x_4\rightarrow p_5\dashrightarrow k_2$, respectively. Hence, PolyCoD detects an implicit conflict of type indirect between $x_2$ and $x_4$, for KPI $k_2$. Assuming that $x_2$ and $x_4$ are the first and second elements of $\mathcal{X}_{k_2}^{t}$, respectively, the algorithm sets $C_{k_2}^{t}[1,2]=0$.

\subsubsection{\textbf{Repeat for All Affected KPIs}}
The four steps mentioned above are repeated for each KPI $k_i$ 
that are affected dynamically at time $t$. We identify such a set of KPIs, $\mathcal{K}_{\mathrm{aff}}^{t}$, as follows. The matrix  $I_{PK}^{t}\wedge\neg I_{PK}$ captures parameter--KPI relations that emerge at time $t$ but are absent initially. Multiplying this by $\mathbf{1}_m^{\top}$ counts these newly emerging relations for each KPI.
Therefore, $\mathcal{K}_{\mathrm{aff}}^{t}$ contains the KPIs having at least one newly created parameter--KPI relation.
Accordingly, we update the implicit conflict matrices for those KPIs in $\mathcal{K}_{\mathrm{aff}}^{t}$. Algorithm~\ref{algo:ImplicitCD} outlines the dynamic phase of PolyCoD.

\begin{algorithm}[htbp]
\caption{Conflict Detection -- Dynamic Phase}
\label{algo:ImplicitCD}
\LinesNumbered


\KwIn{$I_{XP},A_{PP}^{t},I_{PK}^{t}$}
\KwOut{implicit conflict matrices
$\{C_{k_1}^{t},
C_{k_2}^{t},\dots,
C_{k_q}^{t}\}$}

$R_{PP}^{t}
\gets
I_m\vee A_{PP}^{t}
\vee\left(A_{PP}^{t}\right)^2
\vee\cdots\vee
\left(A_{PP}^{t}\right)^{m-1}$\;

$\mathcal{K}_{\mathrm{aff}}^{t}
\gets
\left\{
k~|~\text{$k$-th col. of}\left[
\mathbf{1}_m^{\top}\wedge
\left(I_{PK}^{t}\wedge\neg I_{PK}\right)
\right] \neq \mathbf{0} 
\right\}$\;


\For{each affected KPI $k\in\mathcal{K}_{\mathrm{aff}}^{t}$}{$c_k^{t}
    \gets
    k\text{-th col. of }I_{PK}^{t}$\;

    $g_k^{t}
    \gets
    \operatorname{BMM}\!\left(R_{PP}^{t},c_k^{t}\right)$\;
    
    $\mathcal{X}_k^{t}
    \gets
    \emptyset$\;

    \For{each xApp index $x\in\{1,\dots,n\}$}{

        $r_x
        \gets
        x\text{-th row of }I_{XP}$\;

        $u_{x,k}^{t}
        \gets
        r_x\wedge\left(g_k^{t}\right)^{\top}$\;

        $U_p^{t}(x,k)
        \gets
        \displaystyle\sum_{\ell=1}^{m}
        u_{x,k}^{t}(\ell)$\;

        \If{$U_p^{t}(x,k)>0$}{

            \textbf{Insert} $x$-th xApp into
            $\mathcal{X}_k^{t}$\;
        }
        \Else{
            \textbf{Report}
            ``The xApp is non-conflicting at $t$''\;
        }
    }

    \If{$\mathcal{X}_k^{t}=\emptyset$}{

        $C_k^{t}
        \gets
        \mathbf{0}_{0\times0}$\;

        \textbf{Report}
        ``No active xApp for $k$-th KPI at  $t$''\;
    }
    \Else{

        $n_k
        \gets
        \left|\mathcal{X}_k^{t}\right|$; Initialize $C_k^{t}\gets\mathbf{0}_{n_k\times n_k}$\;

        \For{$i\gets1$ \KwTo $n_k-1$}{

            \For{$j\gets i+1$ \KwTo $n_k$}{

                $d_{ijk}^{t}
                \gets
                u_{x_i,k}^{t}\cdot u_{x_j,k}^{t}$\;

                \If{$d_{ijk}^{t}=0$}{

                    $C_k^{t}[i,j]
                    \gets0$\;

                    \textbf{Report}
                    ``Implicit of type indirect''\;
                }
                \Else{

                    $C_k^{t}[i,j]
                    \gets1$\;

                    \textbf{Report}
                    ``Implicit of type direct''\;
                }
            }
        }
    }
}
\end{algorithm}

\textbf{Algorithm Explanation:}
Algorithm~\ref{algo:ImplicitCD} takes three matrices as input: the xApp--parameter incidence matrix $I_{XP}\in\{0,1\}^{n\times m}$, the dynamic parameter--KPI incidence matrix $I_{PK}^{t}\in\{0,1\}^{m\times q}$ and the parameter--parameter adjacency matrix $A_{PP}^{t}\in\{0,1\}^{m\times m}$. The output is the collection of KPI-specific implicit conflict matrices $\{C_{k_1}^{t},C_{k_2}^{t},\dots,C_{k_q}^{t}\}$.

In \textbf{Line~1}, Algorithm~\ref{algo:ImplicitCD} constructs the parameter reachability matrix $R_{PP}^{t}$ that captures zero-hop, one-hop, and multi-hop parameter--parameter relations.
In \textbf{Line~2}, the set of affected KPIs $\mathcal{K}_{\mathrm{aff}}^{t}$ is computed.
Next, in \textbf{Line~3}, it iterates only over each affected KPI in $\mathcal{K}_{\mathrm{aff}}^{t}$ as follows.
In \textbf{Lines~4-5}, it extracts the dynamic parameter--KPI vector $c_k^{t}$ from $I_{PK}^{t}$, then it computes $g_k^{t}$ to congregate all influential parameters. 
In \textbf{Lines~7--14}, Algorithm~\ref{algo:ImplicitCD} does the following for each xApp index $x$. It first computes the active parameter vector $u_{x,k}^{t}$, then it calculates the number of active parameters, i.e.,  $U_p^{t}(x,k)$. If $U_p^{t}(x,k)>0$, then it  marks the $x$-th xApp as active for KPI $k$ at time $t$, thereby, insert it into $\mathcal{X}_k^{t}$.

In \textbf{Lines~15--17}, it checks whether any active xApp has been identified. If not, then it declares that no active XApp is found.
Otherwise, in \textbf{Lines~19--28}, it checks for every distinct pair of active xApps, $(x_i,x_j)$, for any overlap in their active parameters, by computing $d_{ijk}^{t}$. If $d_{ijk}^{t}=0$, i.e., no overlap, then both the xApps influence the KPI $k$ through different active parameters. Therefore, PolyCoD detects this as an implicit conflict of type indirect and updates $C_k^{t}[i,j]=0$.
If overlap is found, i.e., $d_{ijk}^{t}>0$, then the $x_i$ and $x_j$ share at least one active parameter; hence, PolyCoD declares this as an implicit conflict of type direct and updates $C_k^{t}[i,j]=1$.

\begin{theorem}[Correctness]
Given $I_{XP}$, $A_{PP}^{t}$, and
$I_{PK}^{t}$,
Algorithm~\ref{algo:ImplicitCD} correctly detects and classifies
implicit conflicts of type direct and type indirect for every pair of
active xApps associated with each KPI.

\end{theorem}

\begin{proof}
For each affected KPI index $k$, Algorithm~\ref{algo:ImplicitCD} extracts the dynamic parameter--KPI vector $c_k^{t}$ from the $k$-th column of $I_{PK}^{t}$. By definition, $c_k^{t}(i)=1$ exactly when parameter $p_i$ has a dynamic relation with KPI $k$ at time $t$. Since any two reachable distinct parameters in a hypergraph with $m$ parameters are connected by a simple directed path of length at most $m-1$, $R_{PP}^{t}$ captures all such reachability relations, including zero-hop reachability through $I_m$. The runtime reachability matrix $R_{PP}^{t}$ satisfies $R_{PP}^{t}[i,j]=1$ exactly when parameter $p_j$ is reachable from parameter $p_i$ through a zero-hop, one-hop, or multi-hop path. Therefore, $g_k^{t}=\operatorname{BMM}\!\left(R_{PP}^{t},c_k^{t}\right)$ identifies all parameters that can dynamically influence KPI $k$. Specifically, $g_k^{t}(i)=1$ if and only if parameter $p_i$ either has a direct dynamic relation with KPI $k$ or can reach a parameter $p_j$ having a dynamic relation with KPI $k$.

Once the influential parameters are identified through parameter reachability, 
then for each xApp $x$, the element-wise logical AND operation $u_{x,k}^{t}=r_x\wedge(g_k^{t})^{\top}$ identifies exactly those parameters controlled by $x$ that can dynamically influence KPI $k$. Hence, $U_p^{t}(x,k)>0$ if and only if $x\in\mathcal{X}_k^{t}$. For each distinct pair of active xApps $x_i,x_j\in\mathcal{X}_k^{t}$, $d_{ijk}^{t}>0$ indicates that they share at least one active parameter, whereas $d_{ijk}^{t}=0$ indicates that they influence the same KPI through disjoint sets of active parameters. Accordingly, Algorithm~\ref{algo:ImplicitCD} detects an implicit conflict of type direct and type indirect, respectively. These two conditions are mutually exclusive and exhaustive, and each unordered pair of distinct active xApps is examined exactly once. Thus, Algorithm~\ref{algo:ImplicitCD} correctly identifies both types of implicit conflicts. 

\end{proof}

\textbf{Complexity Analysis of Algorithm~\ref{algo:ImplicitCD}:}
We consider $n$ xApps, $m$ parameters, and $q$ KPIs out of which $q_t=\left|\mathcal{K}_{\mathrm{aff}}^{t}\right|$ be the number of affected KPIs at time $t$. Constructing the parameter reachability matrix, $R_{PP}^t$, requires $O(m^3)$ time using the Boolean variant of Floyd--Warshall algorithm. 

For each affected KPI $k$, computing $g_k^{t}$ requires $O(m^2)$ time. Then, for each xApp, computing the active parameter vector $u_{x,k}^{t}$ and the number of active parameters $U_p^{t}(x,k)$ requires $O(m)$ time. Therefore, identifying all active xApps requires $O(nm)$ time for each $k$. Next, the algorithm evaluates every pair of active xApps for potential conflicts. Since there are at most $O(n_k^2)$ pairs, computing a dot product, for each pair, requires $O(m)$ time. Hence, the pairwise conflict detection needs $O(n_k^2m)$ time for each $k$, leading to a total time complexity of 
\[
\resizebox{\columnwidth}{!}{$
O\!\left(m^3+\sum_{k=1}^{q_t}\left(m^2+nm+n_k^2m\right)\right)
=
O\!\left(m^3+m^2q_t+n_k^2mq_t\right).
$}
\]

\subsection{\textbf{Capturing Conflicting Behavior into Input Matrices}} 
\label{subsubsec:overlap_common_icp}
A direct conflict between two xApps, $x_i$ and $x_j$, occurs for a common parameter $p$ when both $x_i$ and $x_j$ simultaneously require certain ranges for $p$ that overlap with each other.
It may happen that, despite sharing the common parameter $p$, $x_i$ and $x_j$ do not conflict because the ranges of $p$ required by these two xApps are disjoint. It may also happen that $x_i$ and $x_j$ demand the same range for $p$, but at different points in time, therefore, not conflicting with each other directly. In such scenarios, our hypergraph-based model will have no connections at the xApp--parameter level, resulting in $0$ entries at the corresponding positions in $I_{XP}$. 
Another possibility arises: two xApps involved in direct conflict at one time point can move towards a non-conflicting situation at another time point, as their required ranges for common parameters change over time. This also changes the matrix $I_{XP}$ over time, which we can capture by periodically running PolyCoD. 
Hence, PolyCoD always starts with xApp--parameter dependencies in $I_{XP}$ that are truly involved in some conflicts. Its novelty and effectiveness are in correctly identifying those conflicts in polynomial time, making it applicable for Near-RT RIC.

Note that the above-mentioned conditions on the ranges of common parameters do not affect the parameter-KPI-level associations in $I_{PK}$; hence, they do not update any indirect conflicting behavior. Nonetheless, the dynamic phase of PolyCoD captures sudden changes at the parameter-KPI level that emerge at runtime, leveraging the input matrices $I_{PK}^t$ and $A_{PP}^t$.
During our experiments, we thoroughly consider all such scenarios by generating data appropriately, running simulations for a reasonable amount of time, and analyzing PolyCoD across both conflicting and non-conflicting scenarios.

\subsection{\textbf{Root-Cause Analysis for Running Example}} 
\label{subsubsec:overlap_common_icp} 

Table~\ref{tab:conflict_root_cause_analysis} summarizes the detected conflicts and their root causes for our running example depicted in Figure~\ref{fig:xAppParameterKPI} and~\ref{fig:parameter_kpi_runtime_hypergraph}. The four columns report the conflict type, the affected KPI, the root-cause parameters along with their paths, and the corresponding xApp pair, respectively. For example, the first row identifies a direct conflict between $x_1$ and $x_4$ for $k_1$ through their common parameter $p_1$. The third row identifies an indirect conflict between $x_1$ and $x_2$ because their different active parameters $\{p_1,p_3\}$ and $\{p_2\}$ affect the same KPI $k_1$. Finally, the last row reports an implicit conflict between $x_2$ and $x_4$ as they  affect $k_2$ at runtime through the paths: $p_2\rightarrow p_5\dashrightarrow k_2$, $p_1\rightarrow p_2\rightarrow p_5\dashrightarrow k_2$, and $p_5\dashrightarrow k_2$.

\begin{table}[t]
\centering

\footnotesize
\setlength{\tabcolsep}{3.2pt}
\renewcommand{\arraystretch}{1.10}
\resizebox{\columnwidth}{!}{%
\begin{tabular}{c c c c}
\toprule

\rowcolor{headergray}
\textbf{Conflict Type}
&
\textbf{Affected KPI}
&
\textbf{Involved Param.}
&
\textbf{Involved  xApps}
\\

\midrule

Direct
&
$k_1$
&
$p_1$
&
$(x_1,x_4)$
\\

\rowcolor{headergray}
Direct
&
$k_1$
&
$p_2$
&
$(x_2,x_3)$
\\

Indirect
&
$k_1$
&
$\{p_1,p_3\}\& \{p_2\}$
&
$(x_1,x_2)$
\\

\rowcolor{headergray}
Indirect
&
$k_1$
&
$\{p_1,p_3\}\& \{p_2\}$
&
$(x_1,x_3)$
\\

Indirect
&
$k_1$
&
$\{p_2\} \& \{p_1,p_5\}$
&
$(x_2,x_4)$
\\

\rowcolor{headergray}
Indirect
& $k_1$ & $\{p_2\} \& \{p_1,p_5\}$
& $(x_3,x_4)$
\\

Implicit: indirect
&
$k_2$
&
$\substack{
p_2\rightarrow p_5,\\
p_1\rightarrow p_2\rightarrow p_5,\;p_5
}$
&
$(x_2,x_4)$
\\

\bottomrule
\end{tabular}%
}

\vspace{2pt}

\parbox{\columnwidth}{%
\scriptsize

}

\caption{Root-cause analysis for running example}
\label{tab:conflict_root_cause_analysis}

\end{table}

%% file: 5_experiment_and_results.tex
\section{Experimental Evaluation} 
\label{sec:result}
A real-world environment capturing all conflict types is difficult to construct. O-RAN deployments involve multiple multi-vendor-developed xApps, many of which are proprietary; hence, making large-scale simulation with them is mostly infeasible. Moreover, deploying multiple xApps does not always guarantee the occurrence of diverse conflicts, particularly indirect or implicit ones. Also, inducing them in a real system through parameter manipulation under varying network conditions is extremely difficult. 
Therefore, to overcome these challenges and demonstrate the efficacy of  PolyCoD, we devised the following three experiments.

\begin{itemize}
     \item Rigorous numerical evaluation for large-scale experiments, hence, demonstrating the scalability 
    \item MATLAB-based system-level simulation mimicking real-world scenarios and conflicting behaviors
    \item Comparison with four existing models in~\cite{shami2025ran,wadud2026ai,del2025pacifista,zolghadr2025learning}
\end{itemize}
\textbf{Experimental Setup}: All the above-mentioned three experiments are conducted on a workstation running Microsoft Windows, equipped with a 13th-generation Intel Core i7-13700 processor (24 cores) and 32 GB of RAM. 
The subsequent sections describe each of these experiments in detail. 

\subsection{ Numerical Evaluation }
\label{sec:numerical}

\subsubsection{Simulation Setup and Data Generation}
We conduct a Python-based simulation for this experiment, implementing PolyCoD in Python. For a fixed number of xApps (\#$x$), parameters (\#$p$), and KPIs (\#$k$), we use the HyperNetX package to generate two-level hypergraphs by randomly creating xApp--parameter and parameter--KPI associations, as well as graph structures for parameter--parameter dependencies, to analyze both the static and dynamic phases of PolyCoD. 
We allow multiple xApps to share the same parameter, enabling direct conflicts and creating indirect dependencies through shared KPIs. 
In particular (as a representative), we allow at least $1$ and at most $10$ parameters to be randomly associated with each xApp. We use $42$ as the default random seed for this purpose, thus making the generated hypergraphs completely reproducible. In addition, to analyze the dynamic phase, we generate parameter-parameter dependencies by randomly allowing $6\%$ connections among parameters in each run of PolyCoD for the given input configuration $(\#x,\#p,\#k)$. Note that during the static phase, we assume no such dependencies among parameters.  
Next, we generate the corresponding incidence and adjacency matrices for those randomly created hypergraphs and graphs, and pass them to PolyCoD as inputs.

\subsubsection{ Working Execution Explaining Static Phase}
\label{sec:working_execution_sta} 
For an initial analysis, we consider the input configuration $(\#x,\#p,\#k)=(20,50,10)$. 
To provide a more realistic and plausible analysis, we consider $30$ different sets of randomly generated hypergraphs (captured in $I_{XP}$ and $I_{PK}$) for this configuration and evaluate Algorithm~\ref{algo:CD} of PolyCoD on each set.
Columns 1-3 of Table~\ref{tab:kpi_conflict_case7_run22} present detailed conflict information for one of the $30$ sets as a representative. 
In particular, $\langle DC,(x,p)\rangle$ and $\langle IC,(x,p)\rangle$ in Columns 2 and 3 report the direct (DC) and indirect (IC) conflict count, respectively, together with the numbers of distinct xApps and parameters (i.e., ($x,p)$) involved.
The maximum $(DC:38, IC:115)$ and minimum $(DC:3, IC:12)$  number of direct and indirect conflicts occur for the KPI $k_2$ and $k_{10}$, involving $18$ xApps and $11$ parameters, and $6$ xApps and $4$ parameters, respectively. 

\subsubsection{ Working Execution Explaining Dynamic Phase}
\label{sec:working_execution_dyn} 
For each of the $30$ different sets of the input configuration $(20,50,10)$, we run the dynamic phase of PolyCoD, i.e., Algorithm~\ref{algo:ImplicitCD}, consecutively $30$ times, where at each time $t$, it considers a separate dynamic parameter–KPI association captured in $I_{PK}^t$ and a separate dynamic parameter–parameter dependencies in $A_{PP}^t$. Note that for each of the $30$ different sets of $(20,50,10)$, the respective xApp-parameter and parameter–KPI associations are already available in $I_{XP}$ and $I_{PK}$, respectively. We create $I_{PK}^t$ from $I_{PK}$, by randomly updating only $10\%$ entries of $I_{PK}$ at time $t$. As mentioned earlier, parameter--parameter dependencies in $A_{PP}^t$ are obtained by randomly allowing $6$\% connections among parameters for each run of Algorithm~\ref{algo:ImplicitCD}.
Therefore, in total, we run Algorithm~\ref{algo:ImplicitCD} for $30\times30=900$ different cases against this input configuration. 

Columns 4-5 of Table~\ref{tab:kpi_conflict_case7_run22} report the conflict information for one of these cases having the maximum conflict count. $\langle IDC,(x,p)\rangle$ and $\langle IIC,(x,p)\rangle$ report the count of implicit conflict of type direct and indirect, respectively, along with the number of involved xApps and parameters.
While for $k_2$, the maximum DC and IC are reported during the static phase, $k_2$ is not responsible for any implicit conflict. Interestingly, $k_9$ yields the maximum number of implicit conflicts: $45$ with $12$ direct (IDC) and $33$ indirect (IIC), involving $10$ xApps and $3$ parameters. This indicates that only three parameters propagate runtime effects to ten distinct xApps and generate more IIC than  IDC. A similar trend in the distribution of IIC and IDC is observed for other KPIs, such as $k_1$ and $k_5$. 

For both the static and dynamic phases, we observe indirect conflicts exceeding direct ones ($530$ vs. $155$ in static and $68$ vs. $38$ in dynamic). This is because disjoint parameter associations among xApps are more likely to occur  than common parameter intersections during random graph and hypergraph generation.

\begin{table}[t]
\centering
\scriptsize
\setlength{\tabcolsep}{2pt}
\renewcommand{\arraystretch}{1}
\resizebox{\columnwidth}{!}{%
\begin{tabular}{c c c c c}
\toprule

\rowcolor{headergray}
\textbf{KPI}
&
\multicolumn{2}{c}{\textbf{Static Phase}}
&
\multicolumn{2}{c}{\textbf{Dynamic Phase}}
\\
\rowcolor{headergray}
&
\shortstack{$\boldsymbol{\langle DC,(x,p)\rangle}$}
&
\shortstack{$\boldsymbol{\langle IC,(x,p)\rangle}$}
&
\shortstack{$\boldsymbol{\langle IDC,(x,p)\rangle}$}
&
\shortstack{$\boldsymbol{\langle IIC,(x,p)\rangle}$}
\\

\midrule

$k_1$
& $\langle10,(9,4)\rangle$
& $\langle26,(9,5)\rangle$
& $\langle8,(7,3)\rangle$
& $\langle20,(8,3)\rangle$
\\

\rowcolor{headergray}
$k_2$
& $\langle38,(18,10)\rangle$
& $\langle115,(18,11)\rangle$
& $\langle0,(0,0)\rangle$
& $\langle0,(0,0)\rangle$
\\

$k_3$
& $\langle11,(10,6)\rangle$
& $\langle34,(10,7)\rangle$
& $\langle0,(0,0)\rangle$
& $\langle0,(0,0)\rangle$
\\

\rowcolor{headergray}
$k_4$
& $\langle15,(12,8)\rangle$
& $\langle63,(13,9)\rangle$
& $\langle5,(4,1)\rangle$
& $\langle1,(2,1)\rangle$
\\

$k_5$
& $\langle18,(12,5)\rangle$
& $\langle48,(12,7)\rangle$
& $\langle6,(6,1)\rangle$
& $\langle9,(6,1)\rangle$
\\

\rowcolor{headergray}
$k_6$
& $\langle16,(13,8)\rangle$
& $\langle75,(14,11)\rangle$
& $\langle2,(4,1)\rangle$
& $\langle4,(4,1)\rangle$
\\

$k_7$
& $\langle18,(14,7)\rangle$
& $\langle73,(14,9)\rangle$
& $\langle0,(0,0)\rangle$
& $\langle0,(0,0)\rangle$
\\

\rowcolor{headergray}
$k_8$
& $\langle12,(9,4)\rangle$
& $\langle43,(11,7)\rangle$
& $\langle5,(4,1)\rangle$
& $\langle1,(2,1)\rangle$
\\

$k_9$
& $\langle14,(11,5)\rangle$
& $\langle41,(11,5)\rangle$
& $\langle12,(9,3)\rangle$
& $\langle33,(10,3)\rangle$
\\

\rowcolor{headergray}
$k_{10}$
& $\langle3,(5,3)\rangle$
& $\langle12,(6,4)\rangle$
& $\langle0,(0,0)\rangle$
& $\langle0,(0,0)\rangle$
\\

\midrule

\textbf{Total}
& \textbf{$155$}
& \textbf{$530$}
& \textbf{$38$}
& \textbf{$68$}
\\
\bottomrule
\end{tabular}%
}
\vspace{2pt}

\caption{KPI-specific conflict summary for $(20,50,10)$}
\label{tab:kpi_conflict_case7_run22}

\end{table}

\subsubsection{Scalability Analysis}
\label{sec:scalability} 
To demonstrate the scalability and the real-world applicability of PolyCoD, we conduct further experiments by varying the number of xApps, parameters, and KPIs.  We consider the range of $[20-1000]$, $[50-8000]$, and $[10-600]$, for xApps, parameters, and KPIs respectively. Using these ranges, we select seven input configurations 
to conduct the experiment.
For each of these seven configurations, we randomly generate $30$ sets and run Algorithm~\ref{algo:CD} on each set. Next, for each of these $30$ sets, we run Algorithm~\ref{algo:ImplicitCD} for $30$ times, resulting in $30\times30=900$ cases of dynamic phases (as explained in Section~\ref{sec:working_execution_dyn}). 
\begin{figure}[h]
    \centering
    \includegraphics[
        width=0.90\columnwidth,
        height=4.9cm
    ]{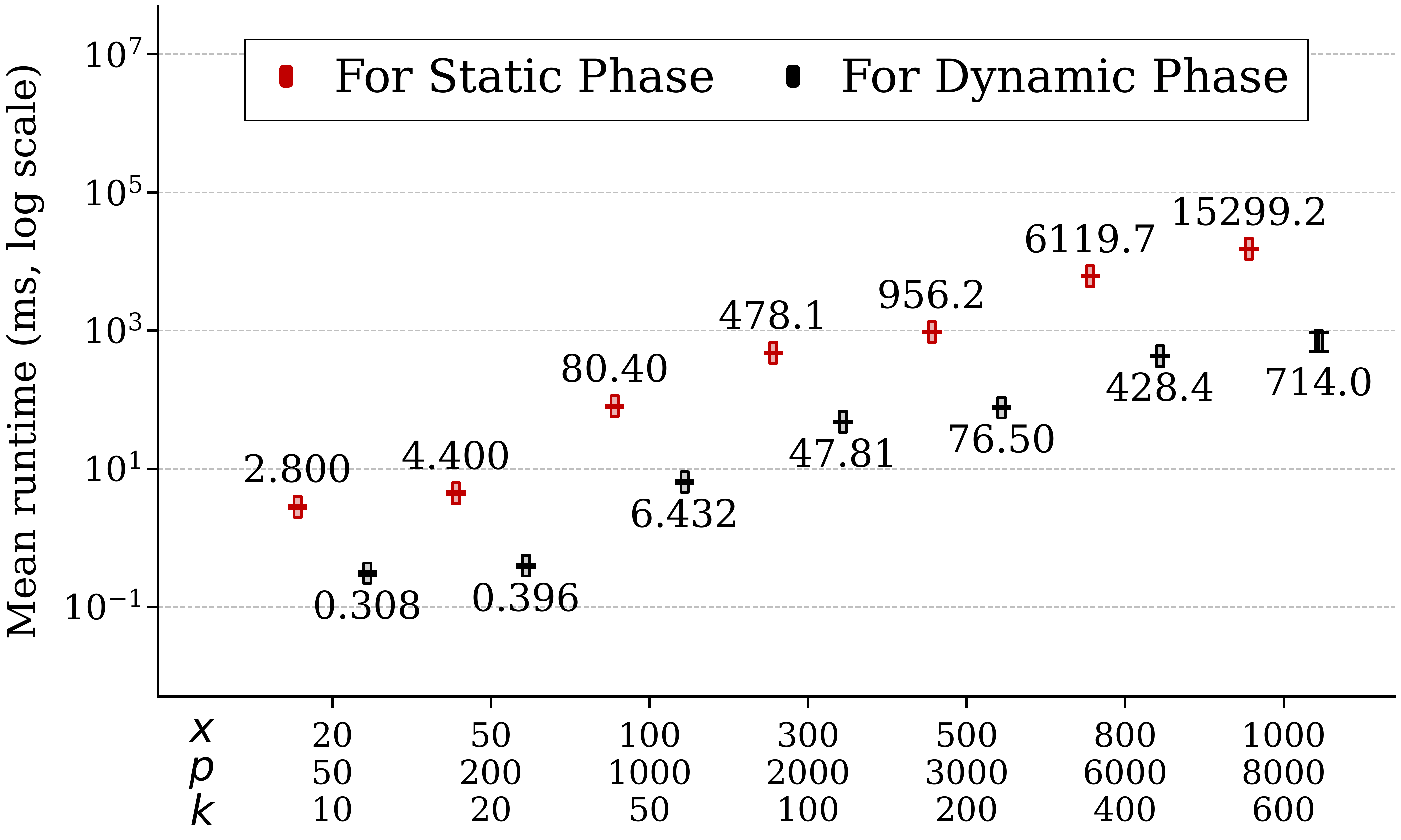}
    \caption{\small Scalability Analysis of PolyCoD}
    \label{fig:runtime1}
\end{figure}
Therefore, the execution times of the static and dynamic phases are averaged over $30$ and $900$ cases, respectively, as reported with a confidence interval across all seven input configurations in Figure~\ref{fig:runtime1}. Evidently, the average execution time increases for both phases as the input size increases. 
However, the dynamic phase requires less time than the static phase because it processes only the KPIs that are affected by sudden changes at runtime (in our case, this corresponds to those 10\% of the $I_{PK}$ entries).

For a smaller input size with xApp and parameter counts $\leq 50$ and $\leq 200$, respectively, the execution times for the static and the dynamic phases are mostly within \SI{4.5}{\milli\second} and \SI{0.4}{\milli\second}, respectively. 
For reasonably large input sizes with $100$ to $500$ xApps and $1000$ to $5000$ parameters, execution time for the static phase remains below \SI{1}{\second}.
Although the static-phase execution time exceeds \SI{1}{\second} for substantially larger configurations with $800$ or more xApps and $6000$ or more parameters, the dynamic phase remains remarkably efficient even as the input scales. For the largest evaluated configuration, $(1000,8000,600)$, the dynamic phase completes in at most \SI{0.714}{\second}. These results demonstrate the practical efficiency of PolyCoD for large-scale deployment in Near-RT RIC O-RAN environments, where 
the dynamic phase is invoked periodically to accommodate runtime updates. 

\begingroup
\color{black}
\subsection{MATLAB-based System-Level Simulation}

\textbf{Simulation Setup and Design}: For the experiment, we use a 5G Toolbox-based~\cite{MathWorks5GToolbox2026} system-level RAN simulation with O-RAN 7.2x functional split in MATLAB. 
As the use case, we consider conflict scenarios during {\em handovers} (the transfer of signals from one cell to another) in O-RAN. The major xApps involved in handover activities in O-RAN are summarized in Table~\ref{tab:xapp_param_range}, along with their respective parameters~\cite{akman2024ric,benzaghta2025data,adamczyk2023detection}. The ranges of these parameters considered in our MATLAB simulation are also mentioned in the table. In total, there are $8$ xApps and $16$ parameters which are associated with $9$ KPIs as listed in Table~\ref{tab:kpi_range_param} along with their ranges considered for the simulation~\cite{polese2023understanding,song2018kpi}. 
We create a realistic simulation environment by allowing up to $100$ User Equipments (UEs) to be connected to the 5G network via any of the $4$ Next Generation NodeBs (gNBs). UEs randomly move from one cell to another, causing an inter-gNB shift, activating these xApps, and updating the parameter values.

We simulate for \SI{10}{\minute}, running the static phase of PolyCoD every \SI{200}{\milli\second}, while the dynamic phase runs periodically at every \SI{10}{\milli\second}. Table~\ref{tab:kpi_conflict} summarizes the results for the maximum implicit conflicts observed during the entire simulation to demonstrate PolyCoD under the most conflict-intensive condition. 

\begin{table}[h]
\centering

\footnotesize
\setlength{\tabcolsep}{3pt}
\renewcommand{\arraystretch}{1.3} 

\vspace{3mm}
\begin{tabular}{>{\raggedright\arraybackslash}p{1.8cm}|
                >{\raggedright\arraybackslash}p{6.2cm}}
\toprule
\rowcolor{headergray}
\textbf{xApps} & \textbf{Parameters with Ranges} \\
\hline
Traffic Steering (TS) &
$\langle$Cell Individual Offset (CIO), $[-6,6]$ dB$\rangle$, 
$\langle$Handover Offset (HO), $[-10,10]$ dB$\rangle$, 
$\langle$PRB Allocation (PRBA), $[10,100]\%$$\rangle$, 
$\langle$Subband Mask (SM), $[1,8]$$\rangle$, 
$\langle$Bandwidth (BW), $[5,100]$ MHz$\rangle$, 
$\langle$Physical Resource Blocks (PRB),$[10,273]\rangle$ \\

\rowcolor{headergray}
Energy Saving (ES) &
$\langle$Transmission Power (TxP), $[20,46]$ dBm$\rangle$, 
$\langle$Remote Electrical Tilt (RET), $[0,15]^\circ$$\rangle$, 
$\langle$Number of Transmit Antennas (\#TA), $[1,8]$$\rangle$ \\

Mobility Load Balancing (MLB) &
$\langle$Cell Individual Offset (CIO), $[-6,6]$ dB$\rangle$, 
$\langle$Handover Offset (HO), $[-10,10]$ dB$\rangle$, 
$\langle$Time-to-Trigger (TTT), $[0,5120]$ ms$\rangle$, 
$\langle$Physical Resource Blocks (PRB), $[10,273]$$\rangle$, 
$\langle$Bandwidth (BW), $[5,100]$ MHz$\rangle$ \\

\rowcolor{headergray}
Quality of Service (QoS) &
$\langle$PRB Allocation (PRB A), $[10,100]\%$$\rangle$, 
$\langle$Physical Resource Blocks (PRB), $[10,273]$$\rangle$, 
$\langle$Bandwidth (BW), $[5,100]$ MHz$\rangle$, 
$\langle$Transmission Power (TxP), $[20,46]$ dBm$\rangle$ \\

Mobility Robustness Optimization (MRO) &
$\langle$Time-to-Trigger (TTT), $[0,5120]$ ms$\rangle$, 
$\langle$Hysteresis (HYS), $[0,10]$ dB$\rangle$, 
$\langle$Cell Individual Offset (CIO), $[-6,6]$ dB$\rangle$, 
$\langle$Handover Offset (HO), $[-10,10]$ dB$\rangle$ \\

\rowcolor{headergray}
Interference Management (IM) &
$\langle$Physical Resource Blocks (PRB), $[10,273]\rangle$, 
$\langle$Resource Control (RC), $[0,10]\rangle$, 
$\langle$Remote Electrical Tilt (RET), $[0,15]^\circ$$\rangle$, 
$\langle$Transmission Power (TxP), $[20,46]$ dBm$\rangle$, 
$\langle$Number of Transmit Antennas (\#TA), $[1,8]$$\rangle$ \\

Anomaly Detection (AD) &
$\langle$Anomaly Threshold (AT), $[0,1]\rangle$ \\
\rowcolor{headergray}
GeoLocation (GEO) &
$\langle$Weight of RSRP ($w$RSRP), $[0,1]$$\rangle$, 
$\langle$Weight of SINR ($w$SINR), $[0,1]$$\rangle$, 
$\langle$Weight of Throughput ($w$Th), $[0,1]\rangle$ \\
\bottomrule
\end{tabular}
\caption{xApps and their corresponding parameters~\cite{akman2024ric,benzaghta2025data,adamczyk2023detection}}
\label{tab:xapp_param_range}
\end{table}

\begin{table}[h]
\centering

\footnotesize
\setlength{\tabcolsep}{3pt}
\renewcommand{\arraystretch}{1.1}

\begin{tabular}{p{2.5cm}|p{1.8cm}|p{3.8cm}}
\toprule
\rowcolor{headergray}
\textbf{KPIs} & \textbf{Range} & \textbf{Related Parameters} \\
\hline

\makecell[l]{Call Drop Rate \\ (CallDrop)} & $[0,10]\%$ & CIO, HO, TTT, HYS, wSINR \\
\rowcolor{headergray}
Handover Success Rate (HOSR) & $[80,100]\%$ & CIO, HO, TTT, HYS, wSINR, PRB \\
Power Consumption (Power)& $[0,100]\%$ & TxP, RET, \#TA \\
\rowcolor{headergray}
Call Blocking Rate (CallBlock) & $[0,10]\%$ & PRB A, PRB, BW \\
Resource Utilization (ResUtil) & $[0,100]\%$ & PRB, BW, RC \\
\rowcolor{headergray}
Signal-to-Interference-plus-Noise Ratio (SINR) & $[-10,30]$ dB & TxP, RET, PRB \\
Traffic Load (TL) & $[0,100]\%$ & PRB, BW \\
\rowcolor{headergray}
Energy Efficiency (EE) & $[0,1]$ & TxP, RET, \#TA \\
Throughput (Thgh) & $[0,1000]$ Mbps & BW, PRB \\
\bottomrule
\end{tabular}
\caption{KPIs with their ranges, and related parameters~\cite{polese2023understanding,song2018kpi}}
\label{tab:kpi_range_param}
\end{table}

\textbf{Results for Static Phase:}
For the configuration $(8,16,9)$, Algorithm~\ref{algo:CD} reports multiple direct (DC) and indirect conflicts (IC) for each of the $9$ KPIs as shown in Column 2 of Table~\ref{tab:kpi_conflict}. 
As observed through our simulation, for KPI \textit{HOSR}, xApp TS requests the parameter CIO within the range $[2.5, 5.3]$dB, while xApp MRO requires $[4.2, 5.5]$dB for CIO, resulting in a direct conflict between TS and MRO, due to the overlap between ranges. On the other hand, for the same KPI \textit{HOSR}, an indirect conflict occurs between the xApps TS and GEO as they influence \textit{HOSR} through the parameter sets, \{CIO, HO, and PRB\} and \{wSINR\}, respectively. 
As shown in Table~\ref{tab:kpi_conflict}, the KPI \textit{HOSR} and \textit{SINR}  have the highest numbers of direct conflicts, with $8$ each, whereas \textit{HOSR} has the highest number of indirect conflicts, i.e., $7$. For the KPIs \textit{Power, CallBlock, TL, EE, Thgh}, no indirect conflict is found.  
In total, $50$ direct and $15$ indirect conflicts occur for this configuration. 

\textbf{Results for Dynamic Phase:}
Like Section~\ref{sec:working_execution_dyn}, for this configuration, at each run of Algorithm~\ref{algo:ImplicitCD}, a separate dynamic parameter–KPI association and parameter–parameter dependencies are created by randomly updating $10$\% of the $I_{PK}$ entries and allowing $6$\% random connections among $16$ parameters. This results in multiple implicit conflicts of type direct (IDC) and indirect (IIC) as reported in Column 3 of Table~\ref{tab:kpi_conflict}.
One such dynamic dependency that incurs the most conflicts is $RC\rightarrow PRB$, i.e., RC now affects PRB, which in turn influences the KPI \textit{HOSR}. Now, due to this new dependency, xApp IM demands PRB to be in $[90,150]$ via RC. At the same time, xApp QoS requests PRB within $[120,180]$ to maintain {\it HOSR}. 
Since IM and QoS influence HOSR through the common parameter PRB, and their requested ranges overlap, Algorithm~\ref{algo:ImplicitCD} reports an IDC. 
The dependency $RC\rightarrow PRB$ also affects other KPIs, namely, \textit{CallBlock, ResUtil, SINR, TL}, and \textit{Thgh}, which consequently leads to multiple conflicts; the respective conflicting xApp pairs are reported in Column 5 of Table~\ref{tab:kpi_conflict}. 

On the other side, IM influences {\em HOSR} via RC and PRB, while MRO influences {\em HOSR} via CIO. Here, IM and MRO influence {\em HOSR} via different parameters; hence, Algorithm~\ref{algo:ImplicitCD} reports an IIC.
The maximum implicit conflict occurs for the KPI {\em SINR}, which involves five conflicting xApp pairs. Among them, one pair is classified as IDC due to the common parameter PRB with overlapping requested ranges, while four pairs influence {\em SINR} through different parameters and are therefore classified as IIC. 
For the KPIs \textit{CallBlock, Power,} and {\it EE}, no implicit conflict is reported.
For this configuration, Algorithm~\ref{algo:ImplicitCD} detects $5$ IDCs and $16$ IICs, resulting in a total of $21$ implicit conflicts.

\begin{table}[t]
\centering
\scriptsize
\setlength{\tabcolsep}{1.8pt}
\renewcommand{\arraystretch}{1.05}

\resizebox{\columnwidth}{!}{%
\begin{tabular}{lcccc}
\toprule
\rowcolor{headergray}
\textbf{KPI} &
\shortstack{\textbf{Sta. Ph.}\\\textbf{DC/IC}} &
\shortstack{\textbf{Dyn. Ph.}\\\textbf{IDC/IIC/Total}} &
\textbf{Paths} &
\textbf{Conflicting xApp pairs} \\
\midrule

CallDrop
& $3/3$
& $0/0/0$
& ---
& --- \\

\rowcolor{headergray}
HOSR
& $8/7$
& $1/3/4$
& $RC\rightarrow PRB\dashrightarrow HOSR$
& \shortstack[l]{
$(\mathrm{IM},\mathrm{QoS})$,
$(\mathrm{IM},\mathrm{MRO})$,\\
$(\mathrm{IM},\mathrm{GEO})$,
$(\mathrm{QoS},\mathrm{MRO})$
} \\

Power
& $3/0$
& $0/0/0$
& ---
& --- \\

\rowcolor{headergray}
CallBlock
& $6/0$
& $0/1/1$
& $RC\rightarrow PRB\dashrightarrow CallBlock$
& $(\mathrm{IM},\mathrm{TS})$ \\

ResUtil
& $7/3$
& $1/3/4$
& $RC\rightarrow PRB\dashrightarrow ResUtil$
& \shortstack[l]{
$(\mathrm{IM},\mathrm{QoS})$,
$(\mathrm{IM},\mathrm{TS})$,\\
$(\mathrm{IM},\mathrm{MLB})$,
$(\mathrm{TS},\mathrm{QoS})$
} \\

\rowcolor{headergray}
SINR
& $8/2$
& $1/4/5$
& $RC\rightarrow PRB\dashrightarrow SINR$
& \shortstack[l]{
$(\mathrm{IM},\mathrm{QoS})$,
$(\mathrm{IM},\mathrm{TS})$,\\
$(\mathrm{IM},\mathrm{MLB})$,
$(\mathrm{ES},\mathrm{TS})$,\\
$(\mathrm{ES},\mathrm{MLB})$
} \\

TL
& $6/0$
& $1/2/3$
& $RC\rightarrow PRB\dashrightarrow TL$
& \shortstack[l]{
$(\mathrm{IM},\mathrm{QoS})$,
$(\mathrm{IM},\mathrm{TS})$,\\
$(\mathrm{IM},\mathrm{MLB})$
} \\

\rowcolor{headergray}
EE
& $3/0$
& $0/0/0$
& ---
& --- \\

Thgh
& $6/0$
& $1/3/4$
& $RC\rightarrow PRB\dashrightarrow Thgh$
& \shortstack[l]{
$(\mathrm{IM},\mathrm{QoS})$,
$(\mathrm{IM},\mathrm{TS})$,\\
$(\mathrm{IM},\mathrm{MLB})$,
$(\mathrm{TS},\mathrm{QoS})$
} \\

\midrule
\textbf{Total}
& \textbf{$50/15$}
& \textbf{$5/16/21$}
& ---
& $21$ pairs \\
\bottomrule
\end{tabular}%
}

\caption{Conflict summary for the $(8,16,9)$
configuration}
\label{tab:kpi_conflict}
\end{table}

\subsection{Comparison with Baselines}
\label{subsec:baseline_comparison}
To further establish the effectiveness of PolyCoD, we compare it with four machine learning models for conflict detection, 
which have been used in very recent works,~\cite{shami2025ran},~\cite{wadud2026ai},~\cite{del2025pacifista}, and~\cite{zolghadr2025learning}. 
Among them, only \cite{shami2025ran} considers all three types of conflicts and employs a two-layer Graph Convolutional Network (GCN) for classifying conflicts. Hence, we start by comparing both the static and dynamic phases of PolyCoD with the GCN model as used in~\cite{shami2025ran}. 

\subsubsection{Comparing Both Phases with the GCN Model}
The two-layer GCN in~\cite{shami2025ran} learns the conflict classes from node features and graph neighborhoods.  
For the experiment, the authors in~\cite{shami2025ran} consider $10$ xApps, $15$ parameters, and $20$ KPIs, which we also consider for a fair comparison with the GCN model.
Following~\cite{shami2025ran}, in our setup, the GCN is trained by randomly generating $1200$ xApp-parameter-KPI relationships where we allow dynamic changes between $20$ different xApp-parameter pairs, $26$ different parameter-KPI pairs, and $6$ different parameter-parameter pairs.
For each of these $1200$ instances, a total of $200$ conflicts have been observed, including $50$ direct, $130$ indirect, and $20$ implicit. 
Once the GCN is trained, it is tested on $240$ different xApp-parameter-KPI relationships generated in the same way as GCN training. In parallel with GCN, we run PolyCoD for each of the $240$ instances, with the static phase executed only once initially and the dynamic phase executed $239$ times. 
For the input configuration $(10,15,20)$, the GCN requires \SI{12.84}{\second} for training and \SI{3.06}{\milli\second} for identifying conflicts, whereas PolyCoD completes conflict detection in \SI{2.29}{\milli\second}.
\begin{figure}[t]
    \centering
    \includegraphics[
        width=\columnwidth,
        height=4cm
    ]{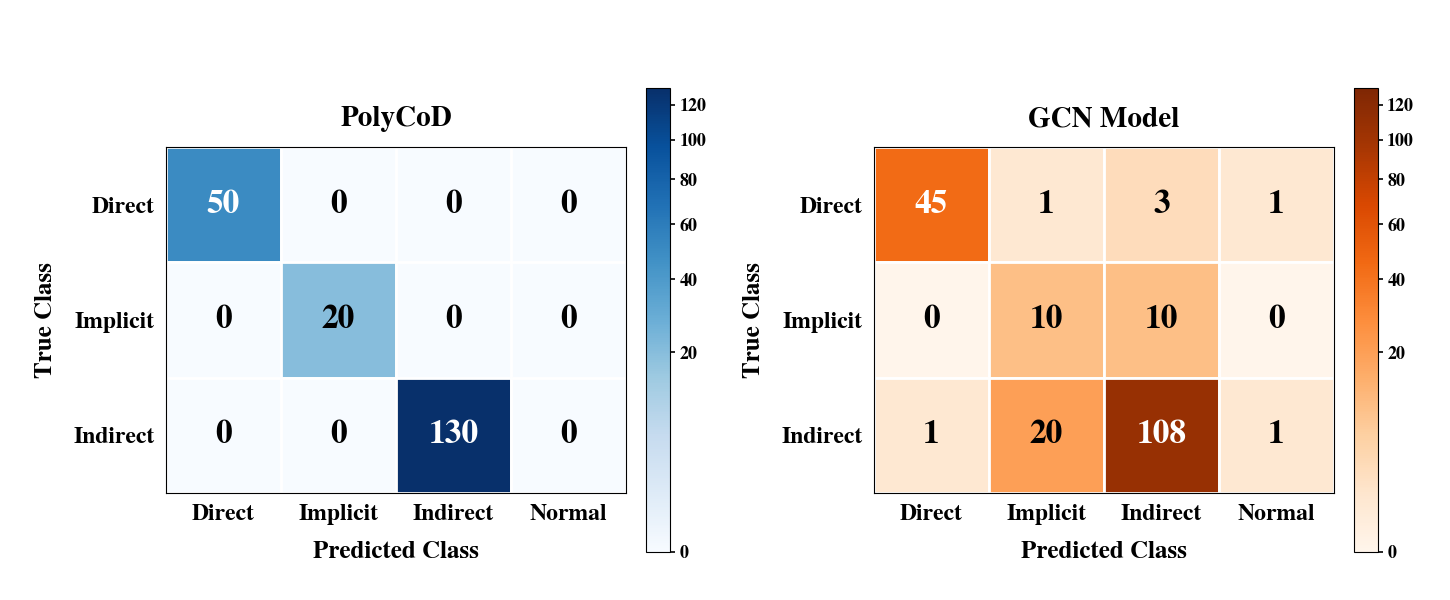}
    \caption{\small Confusion matrices: PolyCoD vs. GCN Model}
    \label{fig:comapre1}
\end{figure}

\textbf{Conflict Detection Capability:} Figure~\ref{fig:comapre1} summarizes the comparative results illustrated using confusion matrices. PolyCoD correctly classifies all $200$ conflicts, achieving $100\%$ accuracy, owing to its correct-by-construction algorithmic design.
However, GCN correctly classifies $163$ conflicts. As shown in Figure~\ref{fig:comapre1}, out of $50$ direct conflicts, GCN correctly classifies $45$, while wrongly predicting $1$ as implicit, $3$ as indirect, and $1$ as {\em no-conflict}. Out of $20$ implicit conflicts, only $10$ are correctly classified, whereas the remaining $10$ are misclassified as indirect. Finally, out of $130$ indirect conflicts, it correctly classifies $108$, while it wrongly predicts $20$ as implicit, $1$ as direct, and $1$ as no-conflict. The $37$ misclassifications by GCN consist of $35$ incorrect conflict-type assignments and $2$ conflicts misclassified as no-conflict. Consequently, GCN achieves an overall accuracy of $163/200 = 81.5\%$.


The above GCN classification yields $97.83$\% precision, $90$\% recall, and $93.75$\% F1 score for direct conflict identification, initiating $1$ false positive and $5$ false negatives. For implicit conflicts, GCN achieves only $32.26$\% precision, $50$\% recall, and $39.22$\% F1 score, identifying $10$ of $20$ true implicit conflicts and producing $21$ false positives ($20$ indirect and $1$ direct).
Whereas for indirect conflicts, GCN attains $89.26$\% precision, $83.08$\% recall, and $86.06$\% F1 score, resulting in $13$ false positives and $22$ false negatives. Overall, GCN achieves $73.11$\% precision, $74.36$\% recall, and $73.01$\% F1 score.
In contrast, for all three types of conflicts, PolyCoD achieves $100$\% precision, recall, and F1 score. 

\begin{figure}[t]
    \centering
\includegraphics[width=0.90\columnwidth,height=4.2cm]{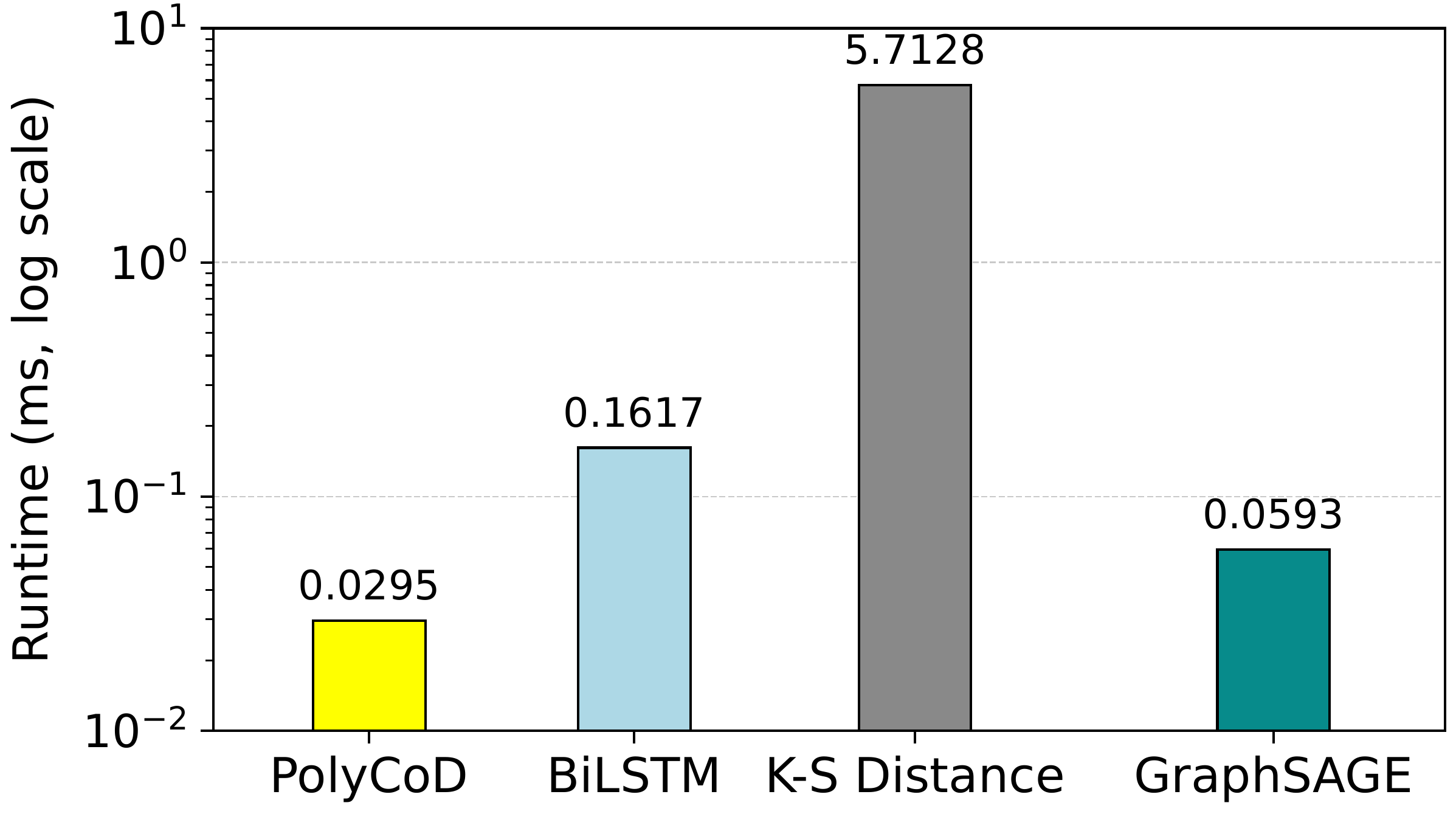}
    \caption{{\small Runtime Comparison}}
    \label{fig:Inference_Time}
\end{figure}

\subsubsection{Comparing Static Phase with Other Models}


In~\cite{wadud2026ai}, a deep learning-based sequence modeling technique, BiLSTM, is used to learn complex patterns in network behavior. GraphSAGE is a graph-based machine learning model that effectively captures structural relationships in graph-structured data and has been applied to conflict detection in~\cite{zolghadr2025learning}. The KS-Distance method is a statistical approach that measures the maximum deviation between two empirical distributions and is used to detect anomalies in data distributions; it has recently been used in~\cite{del2025pacifista} for potential conflict identification. 
For this comparative evaluation against~\cite{del2025pacifista,wadud2026ai} and~\cite{zolghadr2025learning}, we use our MATLAB-based simulation environment for the configuration $(8,16,9)$. The details about the respective xApps, parameters, and KPIs are already presented in Table~\ref{tab:xapp_param_range} and ~\ref{tab:kpi_range_param}. 

\textbf{Analyzing Conflict Detection Capability:} 
Since BiLSTM and GraphSAGE are learning-based models, we need to train them first before applying them to our input configuration. For this purpose, we create a dataset by running our real-time simulation environment for \SI{100}{\milli\second}, then tracing parameter updation due to ongoing xApps activities among 100 UEs, and finally collecting those parameter values. After training, we run BiLSTM and GraphSAGE on a dataset obtained by running the same simulation environment for \SI{400}{\milli\second}.

On the other hand, we implement the KS-Distance method using the SciPy Python package. We use the dataset (parameter values) obtained from the \SI{400}{\milli\second} simulation run. 
We also execute PolyCoD for \SI{400}{\milli\second}, where it detects all $95$ conflicts. In contrast, BiLSTM, GraphSAGE, and KS-Distance detect $75$, $78$, and $87$, resulting in $20$, $17$, and $8$ missed conflicts, respectively. The recall values of BiLSTM, GraphSAGE, and KS-Distance are $78.95\%$, $82.11\%$, and $91.58\%$, with corresponding F1 scores of $88.24\%$, $90.17\%$, and $95.60\%$, respectively. PolyCoD incurs neither a false positive nor misses any true conflict, 
thereby achieving $100\%$ recall, and F1 score.


\textbf{Comparing the Runtime:}
Being learning-based models, the training overheads of BiLSTM and GraphSAGE are \SI{18.549}{\second} and \SI{11.456}{\second}, respectively. However, the KS Distance method incurs no model training time like our 
PolyCoD. Figure~\ref{fig:Inference_Time} depicts the time taken by all these four methods to detect conflicts. For BiLSTM and GraphSAGE, the reported time is only for conflict detection. 

Evidently, PolyCoD is much faster than these three models, offering relative improvements of $81.76\%$, $99.48\%$, and $50.25\%$ w.r.t. BiLSTM, GraphSAGE, and KS-Distance method, respectively. This is because BiLSTM and GraphSAGE require compute-heavy learning time, while KS-Distance relies on repeated cumulative distribution comparison. In contrast, PolyCoD offers a polynomial-time complexity, therefore, guaranteeing a significantly lower runtime even for large-scale practical benchmarks.

%% file: 6_relatedworks.tex
\section{Related Works}
\label{sec:relwork}

In this section, we discuss some relevant prior work in this direction 
\cite{zolghadr2025learning,wadud2026ai,del2025pacifista,shami2025ran,varshney2025xai4c}.  
One recent work, PACIFISTA~\cite{del2025pacifista}, proposes a statistical profiling and hierarchical graph framework for evaluating conflicts. However, it depends on sandbox profiling and repeated statistical characterization as environments change, thereby incurring higher runtime when analyzing more samples. 
An inductive representation learning framework, GraphSAGE, is proposed in~\cite{zolghadr2025learning} to learn hidden relationships among xApps, parameters, and KPIs and dynamically rebuild conflict graphs. However, the graph embedding and inference stages increase computational complexity. 
A very recent work~\cite{wadud2026ai} exploits the latest compute-heavy GNN models, such as SMOTE-GNN and BiLSTM, for conflict detection, classification, and mitigation, with scalability tested only up to 50 xApps, whereas PolyCoD scales to 1000+ xApps and hence remains more practical for real deployment. Another recent work, GRAPHICA \cite{shami2025ran}, uses a graph convolutional network to predict direct, indirect, and implicit conflicts, achieving strong classification performance. The main limitation of \cite{shami2025ran} is the need for labeled datasets, offline training, and retraining in response to evolving xApp scenarios.
XAI4C in~\cite{varshney2025xai4c} uses SHAP-based explanations to expose the features responsible for potential xApp interactions in two network-slicing case studies. It improves interpretability, but does not provide a separate conflict-type classification. 
COMIX~\cite{giannopoulos2025comix} supports proactive direct/indirect conflict checking and reactive implicit-conflict discovery within a generalized management architecture, but its evaluation considers only a direct power-control conflict between two DRL-based xApps. The work in~\cite{adamczyk2023detection} detects and resolves indirect conflicts using predefined parameter groups and priority rules, but does not consider direct or implicit ones. 
QACM~\cite{wadud2024qacm} proposes a QoS-aware optimization strategy to mitigate conflicts by adjusting parameter settings among conflicting xApps. However, its main focus is on post-conflict mitigation rather than lightweight real-time detection. 
Table~\ref{tab:related_work_conflict_types} presents a comparative summary of these existing methods with PolyCoD. 

In contrast to these works, PolyCoD provides an efficient algorithmic solution that can be easily deployed in a large-scale O-RAN framework (e.g., 1K+ xApps and 8K+ parameters). Unlike existing methods, PolyCoD distinguishes between the two types of implicit conflicts (i.e., IID, IIC), as shown in Columns 8 and 9 of Table~\ref{tab:related_work_conflict_types}. Furthermore, due to its lightweight nature, PolyCoD can be used for runtime monitoring and dynamic adaptability, which are difficult with learning-enabled or other compute-heavy methods, such as \cite{zolghadr2025learning,wadud2026ai,del2025pacifista,shami2025ran,giannopoulos2025comix}. 

\begin{table*}[!t]
\centering
\color{black}
\scriptsize
\setlength{\tabcolsep}{3pt}
\renewcommand{\arraystretch}{1.15}

\begin{adjustbox}{max width=\textwidth}

\begin{tabular}{
>{\raggedright\arraybackslash}p{2.2cm}
>{\raggedright\arraybackslash}p{3.5cm}
>{\raggedright\arraybackslash}p{4.2cm}
>{\centering\arraybackslash}p{1.5cm}
ccccc
}

\toprule

\rowcolor{headergray}
\textbf{Method}
& \textbf{Core conflict detection method}
& \textbf{Reported output}
& \textbf{\#xApps considered}
& \textbf{DC}
& \textbf{IC}
& \textbf{ImpC}
& \textbf{IID}
& \textbf{IIC}
\\

\midrule

QACM~\cite{wadud2024qacm}
& Threshold-based parameter analysis
& Conflicting xApps
& Upto 5
& $\checkmark$
& $\checkmark$
& $\checkmark$
& $\times$
& $\times$
\\

\rowcolor{headergray}
PACIFISTA~\cite{del2025pacifista}
& Statistical method
& Conflicting xApps
& Upto 8
& $\checkmark$
& $\checkmark$
& $\checkmark$
& $\times$
& $\times$
\\

GraphSAGE~\cite{zolghadr2025learning}
& GNN-based learning method
& Conflicting xApps
& Upto 4
& $\checkmark$
& $\checkmark$
& $\checkmark$
& $\times$
& $\times$
\\

\rowcolor{headergray}
COMIX~\cite{giannopoulos2025comix}
& Set intersection and parameter clustering
& Conflicting xApps
& Upto 2
& $\checkmark$
& $\checkmark$
& $\checkmark$
& $\times$
& $\times$
\\

GRAPHICA~\cite{shami2025ran}
& GCN-based  learning method
& Conflicting xApps
& Upto 10
& $\checkmark$
& $\checkmark$
& $\checkmark$
& $\times$
& $\times$
\\

\rowcolor{headergray}
Wadud et al.~\cite{wadud2026ai}
& GNN, SMOTE-GNN and BiLSTM-based learning method
& Conflicting xApps
& Upto 50
& $\checkmark$
& $\checkmark$
& $\checkmark$
& $\times$
& $\times$
\\

XAI4C~\cite{varshney2025xai4c}
& SHAP-based method
& Conflict types
& Upto 3
& $\checkmark$
& $\checkmark$
& $\times$
& $\times$
& $\times$
\\

\rowcolor{headergray}
Adamczyk et al.~\cite{adamczyk2023detection}
& Parameter group analysis
& Conflicting xApps 
& Upto 2
& $\times$
& $\checkmark$
& $\times$
& $\times$
& $\times$
\\

\midrule

\textbf{PolyCoD}
& Polynomial-time algorithm
& Conflicting xApps, parameters and conflict types
&  Upto \textbf{1,000}
& $\boldsymbol{\checkmark}$
& $\boldsymbol{\checkmark}$
& $\boldsymbol{\checkmark}$
& $\boldsymbol{\checkmark}$
& $\boldsymbol{\checkmark}$
\\

\bottomrule

\end{tabular}
\end{adjustbox}

\vspace{2pt}

\caption{Comparison of existing
conflict detection methods with PolyCoD.}

\label{tab:related_work_conflict_types}

\end{table*}

%% file: 7_concl.tex
\vspace{-1mm}
\section{Conclusion and Future Work \label{sec:conc}}

Conflict detection among xApps in O-RAN is an important problem to address to ensure desired network performance and maintain dependability. Existing conflict detection approaches often incur high computational overhead, making them difficult to deploy under O-RAN’s strict real-time constraints. To address this, we develop PolyCoD, an efficient, holistic approach that runs in polynomial time and is easily deployable to any real-time O-RAN platform. 
PolyCoD is evaluated on large-scale scenarios and demonstrates improved conflict detection with significantly lower runtime than existing methods, highlighting its effectiveness for intelligent and dynamic O-RAN systems. 
As an immediate next step, we plan to integrate the conflict mitigation into the current approach. Finding the most influential xApps by judiciously applying PolyCoD can be leveraged for this purpose, thereby enabling an end-to-end polynomial-time detection and mitigation framework.
